\documentclass[11pt]{article}

\usepackage{scalerel}
\usepackage{graphicx}
\usepackage{amsmath}
\usepackage{amsfonts}
\usepackage{amssymb}
\usepackage{dsfont}
\usepackage[scr=rsfs]{mathalpha}
\usepackage{braket}
\usepackage{microtype}
\usepackage{bbold}
\usepackage{bm}
\usepackage{pifont}
\usepackage{mathtools}
\usepackage{cite}
\usepackage{cancel}
\usepackage{xcolor}
\usepackage{mdframed}
\usepackage{xpatch}
\usepackage{etoolbox}
\usepackage[normalem]{ulem}
\usepackage[colorlinks=true, linkcolor=blue, filecolor=blue, urlcolor=blue, citecolor=blue]{hyperref}
\usepackage[font=footnotesize,labelfont=bf,width=.9\textwidth]{caption}
\usepackage{slashed}
\usepackage{enumitem}
\usepackage{orcidlink}
\usepackage{multirow}
\usepackage{float}
\usepackage{tensor}
\usepackage{comment}

\usepackage{tikz}
\usepackage{tikz-feynman}
\tikzfeynmanset{compat=1.1.0}
\tikzset{graviton/.style={decorate, decoration={snake, amplitude=.4mm, segment length=1.5mm, pre length=.5mm, post length=.5mm}, double}}
\usetikzlibrary{positioning,decorations.pathmorphing,shapes.misc}

\tikzset{
    scalarline/.style={thick},
    gravitonline/.style={thick,decorate,decoration={snake,amplitude=1.1pt,segment length=5pt}},
    ghostline/.style={thick,dashed},
    vertexdot/.style={circle,fill=black,inner sep=1.4pt},
    diagramlabel/.style={font=\footnotesize}
}
\tikzset{cross/.style={cross out, draw, 
         minimum size=2*(#1-\pgflinewidth), 
         inner sep=0pt, outer sep=0pt}}

\allowdisplaybreaks
\numberwithin{equation}{section}
\newcommand{\beq}{\begin{equation}}
\newcommand{\eeq}{\end{equation}}

\newcommand{\nn}{\nonumber}

\NewDocumentCommand{\hypgeo}{o g g g g}{
    \IfNoValueTF{#1}{\ensuremath{\,{}_2F_1\left( #2, #3; #4; #5 \right)}}{\ensuremath{\,{}^{\vphantom{#1}}_2F_1^{#1}\left( #2, #3; #4; #5 \right)}}}

\NewDocumentCommand{\hypgeopq}{o g g g g g}{
    \IfNoValueTF{#1}{\ensuremath{\,{}_{#2}F_{#3}\left( \left\{#4\right\}; \left\{#5\right\}; #6 \right)}}{\ensuremath{\,{}^{\vphantom{#1}}_{#2}F_{#3}^{#1}\left(\left\{#4\right\}; \left\{#5\right\}; #6 \right)}}}

\NewDocumentCommand{\KdeF}{g g g g g g g g g}{\ensuremath{
    F^{#1}_{#2}\left( \begin{array}{lll}
    \left\{ #3 \right\} &; \left\{ #4 \right\} &; \left\{ #5 \right\} \\
    \left\{ #6 \right\} &; \left\{ #7 \right\} &; \left\{ #8 \right\}
    \end{array} ; #9 \right)
}}

\NewDocumentCommand{\dd}{o g}{
    \IfNoValueTF{#1}{
        \IfNoValueTF{#2}{\mathrm{d}}{\mathrm{d}#2\,}}
        {\mathrm{d}^{#1}#2\,}}

\renewcommand{\title}[1]{\vbox{\center\LARGE{#1}}\vspace{5mm}}
\renewcommand{\author}[1]{\vbox{\center#1}\vspace{5mm}}
\newcommand{\address}[1]{\vbox{\center\footnotesize\em#1}}
\newcommand{\email}[1]{\vbox{\center\footnotesize\tt#1}\vspace{5mm}}

\def\tinyfigeight{\vcenter{\hbox{\scalebox{0.1}{%
\tikz[x=1cm,y=1cm, rotate = 90]{
\draw[line width=6pt] (0,1) circle (1cm);
\draw[line width=6pt, style={decorate, decoration={snake, amplitude = 0.5mm, segment length = 6mm}}] (0,-1.1) circle (1cm);
}}}}}

\def\tinytheta{\vcenter{\hbox{\scalebox{0.1}{%
\begin{tikzpicture}[x=1cm,y=1cm]
\draw[line width=6pt] (0,0) circle (1cm);
\draw[line width=6pt, style={decorate, decoration={snake, amplitude = 0.5mm, segment length = 6mm}}] (-1,0) -- (1,0);
\end{tikzpicture}}}}}

\def\tinydumbscalar{\vcenter{\hbox{\scalebox{0.1}{%
\tikz[x=1cm,y=1cm]{
\draw[line width=6pt] (-1.5,0) circle (1cm);
\draw[line width=6pt] (1.5,0) circle (1cm);
\draw[line width=6pt, style={decorate, decoration={snake, amplitude = 0.5mm, segment length = 6mm}}] (-0.5,0) -- (0.5,0);
}}}}}

\def\tinydumbghost{\vcenter{\hbox{\scalebox{0.1}{%
\begin{tikzpicture}[x=1cm,y=1cm]
\draw[line width=6pt] (-1.5,0) circle (1cm);
\draw[line width=6pt, dash pattern=on 10pt off 10pt] (1.5,0) circle (1cm);
\draw[line width=6pt, style={decorate, decoration={snake, amplitude = 0.5mm, segment length = 6mm}}] (-0.5,0) -- (0.5,0);
\end{tikzpicture}}}}}

\newcommand{\calG}{\mathcal G}

\newcommand{\gendist}{W}

\begin{document}

\begin{titlepage}

\begin{center}

\hfill \\
\hfill \\
\vskip 1cm

\title{ Quantum Gravity on the Sphere: Propagators}

\author{Robert Bourne\,\orcidlink{0009-0001-3375-5835}$^{\tinytheta}$,
Alejandra Castro\,\orcidlink{0000-0003-1485-8393}$^{\tinytheta}$,
Jackson R. Fliss\,\orcidlink{0000-0001-6150-7639}$^{\tinyfigeight}$,\\
Bob Knighton\,\orcidlink{0000-0001-9592-7113}$^{\tinydumbscalar}$,
Y.T. Albert Law\,\orcidlink{0000-0001-7603-8265}$^{\tinydumbghost}$}

\address{$^{\tinytheta}$Department of Applied Mathematics and Theoretical Physics, University of Cambridge,\\
Cambridge CB3 0WA, UK}
\address{$^{\tinyfigeight}$Physique Th\'eorique et Math\'ematique, Universit\'e Libre de Bruxelles,\\
1050 Bruxelles, Belgium}
\address{$^{\tinydumbscalar}$Department of Theoretical Physics, CERN,\\1211 Meyrin, Switzerland}
\address{$^{\tinydumbghost}$Leinweber Institute for Theoretical Physics at Stanford,\\382 Via Pueblo, Stanford, CA 94305, USA}

\email{rjb260@cam.ac.uk, ac2553@cam.ac.uk, jackson.fliss@ulb.be, \\ robert.ivan.knighton@cern.ch, ytalaw@stanford.edu}
\end{center}

\begin{abstract}
We construct the propagator of the graviton and its accompanying ghost field on the round sphere. Although this has been discussed before, we identify a new gauge in which simple hypergeometric functions describe the components of these propagators with no contact terms. This gauge is particularly useful for carrying out loop integrals, which we discuss in our companion work. We also discuss in detail the gauge recently proposed by Moga-Skenderis; we provide a complete description of the graviton and ghost propagators, including non-trivial contact terms that appear in this case.   
\end{abstract}

\end{titlepage}

\tableofcontents
\newpage

\section{Introduction}

The gravitational path integral on the round sphere provides a natural setting for studying quantum gravity with a positive cosmological constant \cite{GibbonsHawking:1977PartitionFunctions,Hartle:1983ai}. Expanding around this saddle gives a perturbative description in which quantum corrections can be organised systematically in the gravitational coupling. Tree-level and one-loop contributions to this path integral have been extensively studied in the past  \cite{Gibbons:1978ji,Christensen:1979iy,Polchinski:1988ua,Fradkin:1983mq, Allen:1983dg, Taylor:1989ua,GRIFFIN1989295, Mazur:1989ch, Vassilevich:1992rk, Volkov:2000ih}, and only recently, the one-loop results have been sorted carefully in \cite{Anninos:2020hfj}; see also    \cite{Law:2020cpj,Maldacena:2024spf,Law:2025ktz,Ivo:2025yek,Law:2025yec,Chen:2025jqm,Law:2026tuk}.
Both tree- and loop-level terms contain important features of quantum gravity in de Sitter space, revealing potential clues about whether a Euclidean gravitational path integral on the sphere can be interpreted as, or related to, a partition function that captures its microscopic nature.  

In this work, we are interested in extending the analysis of the gravitational path integral beyond one loop. Going beyond the Gaussian approximation requires control over the complications that interactions of metric fluctuations and the ghost fields associated with diffeomorphism invariance give rise to. A basic ingredient in this programme is therefore a set of propagators that is both correctly defined at coincident points and sufficiently simple to use in loop calculations.

The focus of this paper is to construct the graviton and ghost propagators on the round sphere $S^D$, with the application to higher-loop diagrams in mind. The construction of these propagators on de Sitter has been extensively recorded in the literature, starting with the work of \cite{Allen1970, ALLEN1987813} and more recently in \cite{Higuchi:2000ge,Higuchi:2001uv,Faizal:2008ns,Frob:2017gez,Moga:2025sqh}, among others. Still, there are aspects overlooked and ambiguities that are essential in carrying out higher-loop computations. One issue is that some of these references work in Lorentzian signature. The analytic continuation to the round sphere is delicate and deserves a separate analysis,\footnote{See, for example, \cite{Folacci:1992xc,Miao:2013isa,Frob:2016hkx,Higuchi:2010xt,Katsevich:2026kgc} for a discussion on analytic continuation of propagators in de Sitter space.} which we will not pursue here; we will work exclusively in Euclidean signature and set up the appropriate assumptions for this case. A second issue is having an expression that can be analytically continued in the dimension $D$ in the interest of implementing dimensional regularisation as a natural gauge-invariant regularisation scheme in loop diagrams. A final issue is the appearance of contact terms in the propagators. Despite the name, the two-point function is a distribution, not a function, and can therefore contain terms involving delta functions. This distinction is important when the propagator has an additional scale (such as a curvature length or mass), since the powers of the most singular terms can vary; hence, solving the equation away from coincident points does not suffice.\footnote{In flat space, the graviton propagator in a generic covariant gauge described below does not contain contact terms. Therefore, we do not expect contact terms in the propagator for a gauge on a curved manifold that has a well-defined flat space limit. The subtlety will be important when this limit fails.}
In this work, we will address these points.

Our main result is to show that there is a choice of covariant gauge in which all components of these propagators can be expressed in terms of simple hypergeometric functions and their derivatives, without additional contact terms. Although the sphere's maximal symmetry strongly constrains the tensor structure of the propagators, the complexity of the remaining scalar functions depends sensitively on the gauge. Our choice makes these functions particularly tractable and supplies the ingredients for the two-loop calculation of graviton-scalar interactions developed in our companion paper \cite{Bourne:TBC}. We also revisit the choice of gauge in \cite{Moga:2025sqh}, where we provide explicit expressions on the sphere (which are not simply analytic continuations of an AdS analysis), and quantify the contribution from contact terms explicitly.

It is instructive to discuss in more detail our choice of gauge and its relevance. The gauge-fixing term added to the gravitational path integral, via standard Faddeev-Popov procedures reviewed in the next section, is given by
\begin{equation}\label{eq:intro-gf-gh-actions}
S_{\text{gf}}[h;g]=\frac{1}{\xi}\int\mathrm{d}^Dx\sqrt{g}\,g^{\mu\nu}\left(\nabla^{\rho}h_{\mu\rho}-\frac{1}{\varepsilon}\nabla_{\mu}h\right)\left(\nabla^{\sigma}h_{\nu\sigma}-\frac{1}{\varepsilon}\nabla_{\nu}h\right)\,,
\end{equation}
with $\xi$ and $\varepsilon$ representing the two gauge parameters which we can freely tune. 
 In $D=4$, the graviton propagator on de Sitter was first constructed in  \cite{Allen1970, ALLEN1987813} where the gauge-fixing parameters were 
\begin{equation}\label{eq:CD-gauge}
    \varepsilon = 2~,\qquad \xi = 1~.
\end{equation}
In \cite{Allen1970, ALLEN1987813} they refer to this choice as the ``standard'' gauge of Christensen-Duff \cite{Christensen:1979iy}; it is also called the de Donder gauge (standard in gravitational waves) or the Feynman gauge (by analogy with gauge theories).  This choice of gauge makes the Gaussian effective action manifestly simpler, and it is standard for evaluating one-loop determinants. In \cite{Turyn:1988af} the analysis of the graviton propagator on the sphere is done in a general number of dimensions where the choice of gauge is 
\begin{equation}\label{eq:Landau-gauge}
    \varepsilon= \frac{1}{D}~, \qquad \xi\to 0^+~,
\end{equation}
which resembles more a Landau gauge. For our purposes, these two choices of gauge provide no real advantage.  The special functions that control the propagator in the gauges \eqref{eq:CD-gauge} and \eqref{eq:Landau-gauge} are cumbersome to manipulate in loop integrals.

In our discussion, there will be two different choices of gauge, which are both characterised by setting 
\begin{equation}\label{eq:intro-super-gauge}
 \xi=\frac{D+1}{D-1}~,
\end{equation}
and differing by their choice of $\varepsilon$. As discussed in \cite{Moga:2025sqh}, the choice of $\xi$ in \eqref{eq:intro-super-gauge} resembles the Fried-Yennie gauge in QED \cite{Fried:1958zz}. At first glance, this choice is not particularly illuminating since the Gaussian effective action does not simplify in any particular way. However, under further specification of $\varepsilon$, one can find two useful scenarios:

\paragraph{SNCT gauge:} In general, the system of ODEs that governs the graviton propagator is tedious to solve, and the resulting special functions are not amenable. An important simplification comes about if, in addition to \eqref{eq:intro-super-gauge}, we select 
\begin{equation}
    \varepsilon= \frac{2D(D-1)}{D^2+D-4}~.
\end{equation}
The simplification is two-fold. First, all of the components of the graviton propagator are controlled by hypergeometric functions. Second, for the purpose of evaluating Feynman diagrams, we can treat the propagator as a normal function, although strictly speaking it is a distribution, where we can promote derivatives to distributional derivatives without the need for contact terms. For this reason, we refer to this gauge as ``SNCT'', i.e., simple and no-contact-terms. For this gauge, we also work out the ghost propagator carefully, making sure zero modes are accounted for, the absence of contact terms is checked, and consistency with BRST invariance is verified.

\paragraph{Moga-Skenderis gauge:} The authors in \cite{Moga:2025sqh} noticed that for $\varepsilon=1$ there is a simple constraint that alleviates the task of solving the PDE that controls the graviton propagator. In particular, away from the coincident limit, the propagator is controlled by the propagator of a massless scalar field (with its zero mode removed).  One curious aspect of this gauge is that setting $\varepsilon=1$ is not compatible with a flat space limit: for Ricci-flat backgrounds, the gauge condition has a zero mode. Although this choice of gauge is perfectly consistent on the sphere, it adds a complication when verifying that the propagator has the appropriate coincident limit that is compatible with the delta function singularity in the Green's equation. We carefully revisit the construction of the propagator in this gauge and account for all contact terms, which in this case are non-trivial. The ghost propagator is also revisited, with contact terms appropriately accounted for and BRST verified.

Finally, the results in both gauges can be checked against the literature. In particular, for $D=4$, the work of \cite{Higuchi:2001uv} constructs the graviton propagator in a general gauge, keeping $\xi$ and $\varepsilon$ arbitrary. For our choice of gauge \eqref{eq:intro-super-gauge}, we find perfect agreement with \cite{Higuchi:2000ge,Higuchi:2001uv} at $D=4$. For the ghost propagator, in $D=4$, \cite{Faizal:2008ns} discusses in Lorentzian signature the counterpart of the analysis we carry out on $S^D$. In the sections below, we discuss in more detail how our results contrast with the other references.

Although we will use the SNCT gauge in \cite{Bourne:TBC} to evaluate two-loop diagrams, we find it instructive to report the solution in the Moga-Skenderis gauge. Both are relatively simple, since their entries are governed by standard hypergeometric functions. However, one appeal of the Moga-Skenderis gauge, relative to SNCT, is that the regular part of the graviton propagator is controlled by a massless field. This might facilitate performing computations in embedding space, as discussed recently in \cite{Lochab:2026zpv,Bassett:2026igj}, although we have not verified this claim.

This paper is organised as follows. The first two sections cover review material and serve to set up notation and conventions. In Sec.\,\ref{sec:grav-eft} we review the perturbative treatment of the gravitational path integral. Sec.\,\ref{sec:bitensors} covers a short review of maximally symmetric bitensors, which are the building blocks of the propagators. Sec.\,\ref{sec:graviton-propagator} starts with a general discussion on how to construct the graviton propagator in a general gauge, and then we specialise to the SNCT gauge. In Sec.\,\ref{sec:alpha-0-gauge}, we discuss the Moga-Skenderis gauge, where we explicitly construct the propagator; although it shares similarities with SNCT, we also emphasise important differences due to contact terms. Sec.\,\ref{sec:ghost-propagator} covers the construction of the ghost propagator for both gauges, where we also discuss consistency with BRST. The appendices contain conventions, complementary material on propagators on $S^D$, a discussion of distributions on $S^D$, and the graviton and ghost propagators in flat space. 

\section{Gravity as a perturbative field theory}\label{sec:grav-eft}

Consider a compact $D$-dimensional manifold $M$. Our object of study is the gravitational path integral
\begin{equation}\label{eq:gpi-pure-gravity}
Z_{\text{grav}}[M]=\int\frac{\mathcal{D}\bar{g}}{|\text{Diff}(M)|}e^{-S_{\text{EH}}[\bar{g}]}\,.
\end{equation}
This integral captures the contributions over all Euclidean metrics $\bar{g}$ quotiented by the gauge group of diffeomorphisms acting on $M$. Metrics are weighted by the Einstein-Hilbert action
\begin{equation}
S_{\text{EH}}[\bar{g}]=-\frac{2}{\kappa^2}\int\mathrm{d}^Dx\sqrt{\bar{g}}\,(R(\bar{g})-2\Lambda)\,,
\end{equation}
with $\kappa^2=32\pi G_N$. While we are ultimately interested in theories with a positive cosmological constant ($\Lambda>0$), we will keep its sign general for the time being.

As it stands, the path integral \eqref{eq:gpi-pure-gravity} is only a formally defined object. For one, the integral over all metrics is not a mathematically well-defined operation. Secondly, even if it were, the integral would not converge, since the conformal mode $\bar{g}=e^{\omega}\hat{g}$ has a wrong-sign kinetic term \cite{gibbons1978path}. Barring a more complete definition of \eqref{eq:gpi-pure-gravity}, a practical approach to computing $Z_{\text{grav}}[M]$ is to perturb around a given saddle of the Einstein equations, defining \eqref{eq:gpi-pure-gravity} as an asymptotic series in the gravitational coupling $\kappa$. Concretely, let $g$ be a background metric on $M$ solving the Einstein equations.\footnote{We will assume here that $g$ is unique. If there are multiple solutions, then we can define \eqref{eq:gpi-pure-gravity} as a sum over different instanton sectors labelled by the different classical metrics.} Then we define
\begin{equation}\label{eq:metricexpand}
\bar{g}_{\mu\nu}=g_{\mu\nu}+\kappa h_{\mu\nu}\,,
\end{equation}
trading the integration over the full metric $\bar{g}_{\mu\nu}$ with integration over the perturbation $h_{\mu\nu}$. With this choice of decomposition, we write the gravitational action as $S_{\text{EH}}[h;g]=S_{\text{EH}}[g+\kappa h]$, where the semicolon in $S_{\text{EH}}[h;g]$ emphasises the role of $g$ as a background field. In expanding around the background metric $g$, we will define covariant derivatives and the raising/lowering of tensor indices with respect to $g$ as opposed to the full metric $\bar{g}$.

\paragraph{Gauge fixing:} To define an effective field theory for the metric perturbation $h$, we must gauge fix the diffeomorphism symmetry on $M$. For the discussion of gauge fixing, it will suffice to consider the action of an infinitesimal gauge transformation, which is generated by a vector field $\zeta$ on $M$. The infinitesimal diffeomorphism induced by $\zeta$ acts on the metric as
\begin{equation}
\delta_{\zeta}\bar{g}=\kappa\mathcal{L}_{\zeta}\bar{g}\,.
\end{equation}
The factor of $\kappa$ is conventional and chosen for notational ease later down the line. To first order in $\zeta$, the operator $\delta_{\zeta}$ generates a symmetry of the Einstein-Hilbert action. When expanding around a background metric $g$, we need to decide how diffeomorphisms act on the deformation $h$. A natural choice is to demand that the background field $g$ is left untouched by the symmetry we wish to gauge, i.e., to define $\delta_{\zeta}g=0$. This implies the transformation rule
\begin{equation}
\delta_{\zeta}h=\mathcal{L}_{\zeta}g+\kappa\mathcal{L}_{\zeta}h\,.
\end{equation}

Gauge fixing is done by introducing a function $F_{\mu}[h;g]$ such that setting $F_{\mu}[h;g]=\omega_{\mu}$ for some $\omega_{\mu}$ fixes the diffeomorphism symmetry. We will take in particular the gauge-fixing functional
\begin{equation}\label{eq:gauge-fixing-functional}
F_{\mu}[h;g]=\nabla^{\nu}h_{\mu\nu}-\frac{1}{\varepsilon}\nabla_{\mu}h\,,\quad h\equiv g^{\mu\nu}h_{\mu\nu}\,,
\end{equation}
where $\varepsilon$ is a continuous parameter that we keep generic for now. We stress that the covariant derivatives are compatible with the background metric $g_{\mu\nu}$. It is important to note that the gauge $\varepsilon=1$ must be treated carefully: the gauge-fixing condition satisfies $F_{\mu}[h;g]=R_{\mu\nu}\nabla^{\nu}H$ for $h_{\mu\nu}=\nabla_{\mu}\nabla_{\nu}H(x)$, implying that the $\varepsilon=1$ gauge has a zero mode on Ricci-flat spacetimes \cite{Moga:2025sqh}. We will return to this point in Sec.\,\ref{sec:alpha-0-gauge}.

Gauge fixing is performed by the usual Faddeev-Popov trick of inserting the identity
\begin{equation}
1=\int\mathcal{D}\zeta\,\delta\left(F_{\mu}[\delta_{\zeta}h;g]-\omega_{\mu}\right)\Delta_{\text{FP}}[\delta_{\zeta}h;g]
\end{equation}
with the Faddeev-Popov determinant
\begin{equation}\label{eq:FP-det}
\Delta_{\text{FP}}[h;g]=\text{det}\left(\frac{\delta(\delta_{\zeta}F_{\mu})}{\delta\zeta^{\nu}}\right)\,.
\end{equation}
Inserting this into $Z_{\text{grav}}[M]$ and using the fact that both the measure $\mathcal{D}h$ and the Einstein-Hilbert action are diffeomorphism invariant, the integral over diffeomorphisms $\zeta$ provides a factor of $|\text{Diff}(M)|$ and we find
\begin{equation}
Z_{\text{grav}}[M]=\int\mathcal{D}h\,e^{-S_{\text{EH}}[h;g]}\delta\left(F_{\mu}[h;g]-\omega_{\mu}\right)\Delta_{\text{FP}}[h;g]\,.
\end{equation}
Since the path integral is independent of $\omega$, we can simply integrate over it with a Gaussian weight without changing the answer, yielding
\begin{equation}\label{eq:gaussian-integral}
Z_{\text{grav}}[M]=\int\mathcal{D}h\,e^{-S_{\text{EH}}[h;g]}\int\mathcal{D}\omega\,\delta\left(F_{\mu}[h;g]-\omega_{\mu}\right)\Delta_{\text{FP}}[h;g]\exp\left(-\frac{1}{\xi}\int\mathrm{d}^Dx\sqrt{g}\,g^{\mu\nu}\omega_{\mu}\omega_{\nu}\right)\,.
\end{equation}
Here $\xi$ is a constant parameter, which smears the gauge-fixing condition.
The integral over $\omega$ is then performed with the help of the delta function. Finally, we can represent the Faddeev-Popov determinant as an integral over ghost fields $(b^{\mu},c^{\mu})$, and we are left with the gauge-fixed path integral
\begin{equation}\label{eq:PI-grav+gh}
Z_{\text{grav}}[M]=\int\mathcal{D}h\,\mathcal{D}'(b,c)\exp\left(-S_{\text{EH}}[h;g]-S_{\text{gf}}[h;g]-S_{\text{gh}}[b,c,h;g]\right)\,,
\end{equation}
where
\begin{equation}
\begin{split} \label{eq:gf-gh-actions}
S_{\text{gf}}[h;g]&=\frac{1}{\xi}\int\mathrm{d}^Dx\sqrt{g}\,g^{\mu\nu}\left(\nabla^{\rho}h_{\mu\rho}-\frac{1}{\varepsilon}\nabla_{\mu}h\right)\left(\nabla^{\sigma}h_{\nu\sigma}-\frac{1}{\varepsilon}\nabla_{\nu}h\right)\,,\\
S_{\text{gh}}[b,c,h;g]&=\int\mathrm{d}^Dx\sqrt{g}\,b^{\mu}\left(\nabla^{\nu}(\mathcal{L}_{c}g+\kappa\mathcal{L}_{c}h)_{\mu\nu}-\frac{1}{\varepsilon}g^{\alpha\beta}\nabla_{\mu}(\mathcal{L}_{c}g+\kappa\mathcal{L}_{c}h)_{\alpha\beta}\right)\,,
\end{split}
\end{equation}
where $\mathcal{L}_c$ is the Lie derivative with respect to the ghost field $c^{\mu}$. Note that in \eqref{eq:PI-grav+gh} the prime denotes that the path integral of the ghost does not include zero modes, to match with \eqref{eq:FP-det}.

\paragraph{Expanding the action:} We are now in a position to read off the propagators and interaction vertices. Since the Einstein-Hilbert and gauge-fixing terms only involve $h$, the full action of the graviton is $S_{\text{grav}}[h;g]=S_{\text{EH}}[h;g]+S_{\text{gf}}[h;g]$. Both the graviton and ghost actions admit expansions in the gravitational coupling:
\begin{equation}\label{eq:action-coupling-power-expansion}
S_{\text{grav}}[h;g]=\sum_{n=-2}^{\infty}\kappa^{n}S^{(n)}_{\text{grav}}[h;g]\,,\quad S_{\text{gh}}[b,c,h;g]=S^{(0)}_{\text{gh}}[b,c,h;g]+\kappa S^{(1)}_{\text{gh}}[b,c,h;g]\,.
\end{equation}
In both cases, the $\kappa$-dependence is chosen so that $S^{(n)}$ is an operator inducing $(n+2)$-valent interaction vertices in the Feynman rules for $n\geq 1$, while $S^{(-2)}$ and $S^{(0)}$ encode the classical on-shell action and kinetic terms, respectively. These read
\begin{equation}\label{eq:grav-ghost-free-actions}
\begin{split}
S_{\text{grav}}^{(-2)}&=-\frac{8\Lambda}{D-2}\text{Vol}_g(M)\,,\\
S_{\text{grav}}^{(0)}&=\frac{1}{2}\int_xh^{\mu\nu}D_{\mu\nu\rho\sigma}h^{\rho\sigma}\,,\\
S^{(0)}_{\text{gh}}&=-\int_xb^{\mu}D^{\text{gh}}_{\mu\nu}c^{\nu}\,,
\end{split}
\end{equation}
where we have introduced the shorthand $\int_x=\int\mathrm{d}^Dx\sqrt{g}$. The graviton and ghost kinetic operators take the explicit form
\begin{equation}\label{eq:graviton-ghost-diff-ops}
\begin{split}
D_{\mu\nu\rho\sigma} &= 2 R_{\mu(\rho\sigma)\nu} -g_{\mu(\rho}g_{\sigma)\nu} \nabla^2 + g_{\mu\nu}g_{\rho\sigma} \left(\frac{2\Lambda}{D-2} + \left( 1-\frac{2}{\varepsilon^2\xi}\right) \nabla^2  \right) \\
&\hspace{0.5cm}+\left( 1-\frac{1}{\xi} \right) \left( g_{\rho(\mu}\nabla_{\nu)}\nabla_{\sigma} + g_{\sigma(\mu}\nabla_{\nu)}\nabla_{\rho} \right) - \left( 1 - \frac{2}{\varepsilon\xi} \right) \left( g_{\mu\nu}\nabla_{(\rho} \nabla_{\sigma)} + g_{\rho\sigma}\nabla_{(\mu}\nabla_{\nu)} \right) \,,\\
D^{\text{gh}}_{\mu\nu} &= -g_{\mu\nu}\nabla^2 -\left(1-\frac{2}{\varepsilon}\right)\nabla_{\mu}\nabla_{\nu} -\frac{2\Lambda}{D-2}g_{\mu\nu} \,.
\end{split}
\end{equation}
Here we have used the equations of motion to rewrite background factors of the Ricci tensor and Ricci scalar which appear when commuting covariant derivatives. As we have made no assumptions about the form of the background solution, the Riemann tensor remains explicit. In later sections, we shall specialise to $S^D$ and use the additional assumption of maximal symmetry to write the Riemann tensor also in terms of $\Lambda$ and the metric.
The graviton propagator is defined by the path integral
\begin{equation}\label{eq:graviton-PI}
G_{\mu\nu\lambda'\tau'}(x,y):=\braket{h_{\mu\nu}(x)h_{\lambda'\tau'}(y)}_0=\frac{\int\mathcal{D}h\,h_{\mu\nu}(x)h_{\lambda'\tau'}(y)e^{-S_{\text{grav}}^{(0)}[h;g]}}{\int\mathcal{D}h\,e^{-S_{\text{grav}}^{(0)}[h;g]}}\,,
\end{equation}
while the propagator for the ghost fields is given by
\begin{equation}\label{eq:ghost-PI}
G^{\text{gh}}_{\mu\nu'}(x,y):=\Braket{b_{\mu}(x)c_{\nu'}(y)}_{0}=\frac{\int\mathcal{D}'(b,c)\,b_{\mu}(x)c_{\nu'}(y)e^{-S^{(0)}_{\text{gh}}[b,c;g]}}{\int\mathcal{D}'(b,c)\,e^{-S^{(0)}_{\text{gh}}[b,c;g]}}~,
\end{equation}
which correspond to the two-point functions in the quadratic theory. Here unprimed indices are associated with the tangent space at $x\in S^D$, and primed indices with the tangent space at $y\in S^D$. 

\paragraph{BRST symmetry:} The full gauge-fixed action is invariant under a fermionic symmetry $Q$ which acts on the graviton and ghost fields as
\begin{equation}
Qh_{\mu\nu}=\mathcal{L}_cg_{\mu\nu}+\kappa\mathcal{L}_ch_{\mu\nu}\,,\quad Q c^{\mu}=\frac{\kappa}{2}[c,c]^{\mu}\,,\quad Qb^{\mu}=-\frac{2}{\xi}F^{\mu}[h;g]\,,
\end{equation}
which is most easily checked by noting that $S_{\text{EH}}[h;g]$ is automatically invariant, that $Q^2h=0$, and that the ghost action can be written as $S_{\text{gh}}=\int_{x}b^{\mu}F_{\mu}[Qh;g]$. Note that the BRST transformation only satisfies $Q^2=0$ when the equation of motion $F_{\mu}[Qh;g]=0$ is satisfied. However, one can introduce a Lagrange multiplier (Nakanishi-Lautrup field) to make $Q^2=0$ valid off-shell.

BRST symmetry implies that correlation functions of $Q$-exact quantities identically vanish. This can be used to derive relationships between various correlation functions. For example, the identity 
\begin{equation}
\Braket{Q(b^{\mu}(x)h_{\rho'\sigma'}(y))}=0
\end{equation}
implies the relationship
\begin{equation}
\frac{2}{\xi}\Braket{F^{\mu}[h;g](x)h_{\rho'\sigma'}(y)}=-\Braket{b^{\mu}(x)\mathcal{L}_cg_{\rho'\sigma'}(y)}-\kappa\braket{b^{\mu}(x)\mathcal{L}_ch_{\rho'\sigma'}(y)}\,.
\end{equation}
The expectation values here are with respect to the full non-linear path integral. Matching to lowest order in $\kappa$, we deduce from \eqref{eq:graviton-PI} and \eqref{eq:ghost-PI} that the graviton and ghost propagators satisfy the first-order differential equation
\begin{equation}\label{eq:brst-consistency-propagators}
\frac{2}{\xi}\left(\nabla^{\nu}G\indices{_\mu_\nu_{\rho'}_{\sigma'}}(x,y)-\frac{1}{\varepsilon}\nabla_{\mu}G\indices{^\nu_\nu_{\rho'}_{\sigma'}}(x,y)\right)=-\nabla_{\rho'}G^{\text{gh}}_{\mu\sigma'}(x,y)-\nabla_{\sigma'}G^{\text{gh}}_{\mu\rho'}(x,y)\,.
\end{equation}
It is important to stress that the first-order relation \eqref{eq:brst-consistency-propagators} is not independent of the differential equation that each propagator satisfies: it can be deduced purely from the Green's equation for the propagator.
See, e.g., \cite{DelbourgoMedrano:1976GravityBRST,Frob:2017gez} for further discussion on BRST in perturbative quantum gravity.

\section{\boldmath Maximally symmetric bitensors on \texorpdfstring{$S^D$}{the sphere}}\label{sec:bitensors}

This section serves as a review of the geometrical objects needed to construct propagators on $S^D$ and the conventions we will use in later sections. Our approach draws on various concepts and methods discussed in \cite{Allen:1985wd,Bandaru:2024qvv}.

 To construct and manipulate two-point functions, we need to introduce objects that depend on two points on the round sphere; this is already manifest in our definitions in \eqref{eq:graviton-PI} and \eqref{eq:ghost-PI}. We consider two points $x,y \in S^D$, with associated tangent spaces $T_x S^D, T_yS^D$, and we will denote the indices at $T_x S^D$ by $\mu,\nu,\ldots$ and the indices at $T_y S^D$ by $\mu',\nu',\ldots$. Unprimed indices are raised with $g^{\mu\nu}(x)$ and primed indices with $g^{\mu'\nu'}(y)$. Tensors that depend on $x$ and $y$, and transform as tensors in the tangent spaces of the points, are coined \textit{bitensors}. In the following, we introduce the basic notation and structures needed to manipulate these objects. %

 \paragraph{$\theta$-bitensors:} The most natural and basic quantity that depends on $x$ and $y$ is the \textit{geodesic distance} between the two points:
\begin{equation}
    \theta(x,y)~, \qquad 0 \leq \theta \leq \pi \ell~.
\end{equation}
This is a scalar bitensor, and from here we can construct two vector bitensors,
\begin{equation}
\begin{aligned}
    \theta^\mu &:= \nabla^\mu \theta~, \\
    \theta^{\mu'} &:= \nabla^{\mu'} \theta~.
\end{aligned}
\end{equation}
Here $\nabla^\mu$ acts on the point $x$ and $\nabla^{\mu'}$ acts on the point $y$. 
These are the tangents of the geodesic $\theta(x,y)$ at points $x$ and $y$, respectively, and have unit norm
\begin{equation}
    \theta^\mu \theta_\mu = \theta^{\mu'} \theta_{\mu'} = 1~.
\end{equation}
The other essential object needed is the parallel propagator $\Lambda^{\mu\nu'}$: the metric between $T_xS^D$ and $T_yS^D$ when the two tangent spaces are identified under parallel transport along the geodesic defining $\theta(x,y)$, i.e., along a great circle. It follows from its definition that $g_{\mu\nu}(x)= \Lambda_\mu^{\phantom{\mu}\nu'}(x,y)\Lambda_{\nu'\nu}(y,x)$ and $g_{\mu'\nu'}(y)= \Lambda_{\mu'}^{\phantom{\mu'}\nu}(y,x)\Lambda_{\nu\nu'}(x,y)$. It is also useful to record
\begin{equation}\label{eq:lambda}
    \Lambda_{\mu\nu'}\theta^\mu = -\theta_{\nu'}~, \qquad \Lambda_{\mu\nu'}\theta^{\nu'} = -\theta_{\mu}~, \qquad\Lambda_{\mu\nu'}\Lambda^{\nu' \rho} = \delta_\mu^{\ \rho}~.
\end{equation}

Any maximally symmetric bitensor can be expressed as a sum of products of $\theta$, $\theta^\mu$, $\theta^{\nu'}$, $g_{\mu\nu}$, $g_{\mu'\nu'}$, and $\Lambda_{\mu\nu'}$ \cite{Allen:1985wd}.  It also follows that covariant derivatives of maximally symmetric bitensors also define maximally symmetric bitensors. This arises from the fact that covariant derivatives of $\theta^\mu$, $\theta^{\nu'}$, and $\Lambda_{\mu\nu'}$  can be expressed in terms of the basis. In particular, we have
\begin{equation}
\begin{aligned}
    \nabla_\mu \theta_\nu &= \frac{1}{\ell} \cot \frac{\theta}{\ell} \left( g_{\mu\nu} - \theta_\mu\theta_\nu \right)~, \\
    \nabla_\mu \theta_{\nu'} &= -\frac{1}{\ell}\csc\frac{\theta}{\ell} \left( \Lambda_{\mu\nu'} + \theta_\mu \theta_{\nu'} \right)~, \\
    \nabla_\mu \Lambda_{\nu\rho'} &=  \frac{1}{\ell} \left(\csc\frac{\theta}{\ell} - \cot \frac{\theta}{\ell} \right)\left( g_{\mu\nu} \theta_{\rho'} + \Lambda_{\mu\rho'}\theta_{\nu} \right)~.
\end{aligned}
\end{equation}

\paragraph{$\sigma$-bitensors:} It will also be useful to introduce another basis for the bitensors, which is more adapted to the round sphere. Following \cite{Bandaru:2024qvv}, we introduce the scalar bitensor
\begin{equation}\label{eq:geodesic-sigma}
    \sigma(x,y) := \cos \frac{\theta(x,y)}{\ell}~, \qquad -1\leq \sigma \leq 1~.
\end{equation}
An advantage of working with $\sigma$, rather than $\theta$,  is that functions in terms of $\sigma$ are single-valued on the round sphere by default. It will also be convenient to introduce
\begin{equation}\label{eq:geodesic-z}
    z(x,y):= \frac{1+\sigma(x,y)}{2}~.
\end{equation}
The corresponding vector bitensors are 
\begin{equation}\label{eq:defn-sigma-mu}
\begin{aligned}
    \sigma^\mu \equiv \nabla^\mu \sigma &= -\frac{1}{\ell}\sin\frac{\theta}{\ell} \theta^\mu~, \\
    \sigma^{\mu'} \equiv \nabla^{\mu'} \sigma &= -\frac{1}{\ell}\sin\frac{\theta}{\ell} \theta^{\mu'}~,
\end{aligned}
\end{equation}
with norms
\begin{equation}
    \sigma^\mu \sigma_\mu = \sigma^{\mu'} \sigma_{\mu'} = \frac{1}{\ell^2}\sin^2 \frac{\theta}{\ell} = \frac{1}{\ell^2}(1-\sigma^2)~.
\end{equation}
It will also be useful to introduce the rank-2 bitensor $\sigma^{\mu\nu'}$, defined as 
\begin{equation}\label{eq:defn-sigma-mu-nu}
    \sigma^{\mu\nu'}:=  \nabla^\mu \sigma^{\nu'}= \frac{1}{\ell^2}\left( \Lambda^{\mu\nu'} + (1-\sigma)\theta^\mu\theta^{\nu'} \right)~.
\end{equation}
The other two covariant derivatives that are useful to record read
\begin{equation}
\begin{aligned}
    \nabla^\mu \sigma^\nu = -\frac{1}{\ell^2} g^{\mu\nu} \sigma~,\qquad
    \nabla^\mu \sigma^{\nu\rho'}= -\frac{1}{\ell^2}g^{\mu\nu}\sigma^{\rho'}~.
\end{aligned}
\end{equation}
From the above, it follows that
\begin{equation}
    \sigma^\mu \sigma_{\mu\nu'} = -\frac{1}{\ell^2} \sigma \,\sigma_{\nu'}~,\qquad 
    \sigma^{\nu'} \sigma_{\mu\nu'} = -\frac{1}{\ell^2} \sigma \,\sigma_{\mu}~, \qquad \sigma_{\mu\nu'} \sigma^{\nu'\rho} = \frac{1}{\ell^4}\delta_\mu^{\ \rho} - \frac{1}{\ell^2}\sigma_\mu\,\sigma^\rho~.
\end{equation}

To construct maximally symmetric bitensors, we will commonly use the basis of  $\sigma$, $\sigma^\mu$, $\sigma^{\nu'}$, $g_{\mu\nu}$, $g_{\mu'\nu'}$, and $\sigma^{\mu\nu'}$. As an example, consider a rank-4 symmetric bitensor $T^{\rho\sigma\lambda'\tau'}$, which will be the building block for the construction of the graviton propagator.  A basis for this tensor is described by the following six bitensors,
\begin{equation}\label{eq:basis-sigma}
    \begin{aligned}
        &\sigma^{\rho(\lambda'}\sigma^{\tau')\sigma} ~,\qquad  \sigma^{(\rho}\sigma^{\sigma)(\lambda'} \sigma^{\tau')}, \qquad \sigma^{\rho}\sigma^{\sigma}\sigma^{\lambda'}\sigma^{\tau'}~, \\
        &g^{\rho\sigma}g^{\lambda'\tau'}~, \qquad g^{\rho\sigma} \sigma^{\lambda'}\sigma^{\tau'}~, \qquad \sigma^{\rho}\sigma^{\sigma} g^{\lambda'\tau'}~.
    \end{aligned}
\end{equation}

 In the following sections, we will construct two-point functions for the graviton and ghost field, at points $x$ and $y$ on $S^D$, by viewing them as bitensors whose components are appropriate Green's functions; at a first pass, this means solving an appropriate set of coupled PDEs on $S^D$. The overarching assumption is that the two-point function is given by a path integral with an invariant measure on the sphere, which implies that the bitensors for the propagators are maximally symmetric and the Green's functions depend only on the geodesic distance between $x$ and $y$. To fully specify the Euclidean propagator, there are two other essential inputs in the construction: we require that singularities only arise when $x=y$, and that this singularity correctly reproduces the delta function appearing in the PDEs governing the propagator. 

\section{Graviton propagator: SNCT gauge}\label{sec:graviton-propagator}

In this section we start the discussion of the graviton propagator on the sphere. We will discuss some general properties, applicable for any choice of gauge parameters. We will then present the SNCT gauge, for which the propagator is controlled by simple special functions and does not exhibit contact terms. 

As we reviewed in Sec.\,\ref{sec:grav-eft}, the quadratic action governing the graviton reads
\begin{equation}
\begin{aligned}
    S^{(0)}_{\rm grav}[h;g] = \frac{1}{2} \int_x \, h^{\mu\nu} \,D_{\mu\nu\rho\sigma}\, h^{\rho\sigma}~,
\end{aligned}
\end{equation}
where, after applying the explicit form of the $S^D$ solution to \eqref{eq:graviton-ghost-diff-ops}, the second-order operator entering here is
\begin{multline}\label{eq:graviton operator}
D_{\mu\nu\rho\sigma} :=  g_{\mu(\rho}g_{\sigma)\nu} \left( \frac{2}{\ell^2} - \nabla^2 \right) + g_{\mu\nu}g_{\rho\sigma} \left( \frac{D-3}{\ell^2} + \left( 1-\frac{2}{\varepsilon^2\xi}\right) \nabla^2  \right) \\+\left( 1-\frac{1}{\xi} \right) \left( g_{\rho(\mu}\nabla_{\nu)}\nabla_{\sigma} + g_{\sigma(\mu}\nabla_{\nu)}\nabla_{\rho} \right) - \left( 1 - \frac{2}{\varepsilon\xi} \right) \left( g_{\mu\nu}\nabla_{(\rho} \nabla_{\sigma)} + g_{\rho\sigma}\nabla_{(\mu}\nabla_{\nu)} \right)~.
\end{multline}
We recall that $\varepsilon$ and $\xi$ are gauge-fixing parameters appearing in the gauge-fixing action \eqref{eq:gf-gh-actions}. The graviton propagator is defined by the path integral
\begin{equation}\label{eq:def-PI-graviton-2-pt}
G_{\mu\nu\lambda'\tau'}(x,y):=\braket{h_{\mu\nu}(x)h_{\lambda'\tau'}(y)}_0=\frac{\int\mathcal{D}h\,h_{\mu\nu}(x)h_{\lambda'\tau'}(y)e^{-S_{\text{grav}}^{(0)}[h;g]}}{\int\mathcal{D}h\,e^{-S_{\text{grav}}^{(0)}[h;g]}}\,,
\end{equation}
and obeys the differential equation
\begin{equation}\label{eq:graviton-green}
     D_{\mu\nu\rho\sigma}G^{\rho\sigma\lambda'\tau'}(x,y) = \Lambda_{\mu}^{\ (\lambda'}\Lambda_{\nu}^{\ \tau')}\delta_g^{(D)}(x,y)~.
\end{equation}
Here $\Lambda_{\mu\nu'}(x,y)$ is the parallel propagator in \eqref{eq:lambda}, which, in short, is the bitensor that relates tensors on the tangent space of each point $x$ and $y$ via parallel transport along a geodesic. Further properties are listed in Sec.\,\ref{sec:bitensors}. It is worth emphasising that  $G_{\mu\nu\lambda'\tau'}(x,y)$ is symmetric under the exchange of $x$ and $y$. Hence $G_{\mu\nu\lambda'\tau'}(x,y)$ also solves a version of \eqref{eq:graviton-green} with appropriate replacements of $x$ and $y$, and of primed and unprimed indices. 

The principles to solve for $G_{\mu\nu\lambda'\tau'}(x,y)$ are the same as for any other propagator; see App.\,\ref{sec:scalar-propagator} for the simplest case of a massive scalar field. The most basic principle is that covariance of the path integral \eqref{eq:def-PI-graviton-2-pt} under the global symmetries of the sphere tells us that $G_{\mu\nu\lambda'\tau'}(x,y) $ is a maximally symmetric bitensor. Using the basis introduced in \eqref{eq:basis-sigma}, we can therefore write the graviton propagator as
\begin{multline}\label{eq:graviton_full_propagator}
    G^{\rho\sigma\lambda'\tau'}(x,y)  = g_0(z)\,\ell^4\sigma^{\rho(\lambda'}\sigma^{\tau')\sigma}+
    g_1(z)\,\ell^4\sigma^{(\rho}\sigma^{\sigma)(\lambda'} \sigma^{\tau')}+
    g_2(z)\,\ell^4\sigma^{\rho}\sigma^{\sigma}\sigma^{\lambda'}\sigma^{\tau'} + \\
    g_3(z)\,g^{\rho\sigma}g^{\lambda'\tau'} + 
    g_4(z)\,\ell^2\left[g^{\rho\sigma} \sigma^{\lambda'}\sigma^{\tau'} +
     \sigma^{\rho}\sigma^{\sigma} g^{\lambda'\tau'}\right]~,
\end{multline}
where the bitensors $\sigma^\mu$, $\sigma^{\mu'}$ and $\sigma^{\mu\nu'}$ are defined in \eqref{eq:defn-sigma-mu} and \eqref{eq:defn-sigma-mu-nu}. The quantities $g_i(z)$, $i=0,\ldots,4$, multiplying each of these bitensors are Green's functions that depend only on the geodesic distance \eqref{eq:geodesic-z}. Note that due to the symmetry under $x\leftrightarrow y$ of \eqref{eq:graviton-green}, we only have five independent distributions rather than six.

When solving the Green's equation, away from the coincident limit, the basis in \eqref{eq:graviton_full_propagator} is convenient when using, e.g., Mathematica packages such as xAct \cite{xAct}. However, when manipulating and evaluating Feynman diagrams, it will be more convenient to trade $\sigma^\mu$, $\sigma^{\mu'}$ for covariant derivatives. One possible rewriting of \eqref{eq:graviton_full_propagator} that will be convenient is
\begin{multline}\label{eq:graviton_split}
    G^{\rho\sigma\lambda'\tau'}(x,y) = \ell^4 \nabla^{(\rho|}\nabla^{(\lambda'}\left[\sigma^{\tau') | \sigma)} \mathsf{g}_1(z) \right] + \ell^4\nabla^\rho\nabla^\sigma\nabla^{\lambda'}\nabla^{\tau'}\mathsf{g}_2(z) \\+ \ell^2\left[ g^{\lambda'\tau'} \nabla^\rho\nabla^\sigma  + g^{\rho\sigma} \nabla^{\lambda'}\nabla^{\tau'} \right]\mathsf{g}_3(z) 
    + \ell^4\sigma^{\rho(\lambda'} \sigma^{\tau')\sigma}\mathsf{g}_4(z) +  g^{\rho\sigma}g^{\lambda'\tau'} \mathsf{g}_5(z)~,
\end{multline}
where the linear map between $g_i(z)$ and $\mathsf{g}_i(z)$ is straightforward, albeit tedious, to work out.

Having decomposed the graviton propagator on a basis that respects the symmetries of the system, we now proceed to discuss solving for $G^{\rho\sigma\lambda'\tau'}$ explicitly. Inserting \eqref{eq:graviton_full_propagator} into \eqref{eq:graviton-green} yields a coupled system of overdetermined ODEs for $g_i(z)$, which, away from the coincident limit, takes the form\footnote{A common strategy to solve propagators in de Sitter and Anti-de Sitter space is to make use of the embedding space formalism; see, for example, \cite{Costa:2014kfa,Sleight:2016hyl}. For the task at hand, the cumbersome aspects associated with the coupled system of ODEs behind \eqref{eq:graviton-green} are not alleviated by this formalism.} 
\begin{equation}\label{eq:horrible-mess}
    \sum_{i=0}^4 \left(D^{(2)}_{ij} \frac{d^2}{dz^2}g_i(z)+ D^{(1)}_{ij} \frac{d}{dz}g_i(z) + D^{(0)}_{ij} g_i(z)\right)=0~,
\end{equation}
where $D^{(a)}_{ij}$ are polynomials in $z$ that depend on parameters $\xi$, $\varepsilon$, and  $D$. The explicit form of these equations can be found in the ancillary Mathematica file. For a generic choice of gauge parameters, the art of solving this system lies in finding suitable redefinitions of $g_i(z)$ and using, for example, an elimination method. This can be achieved; see, for example, \cite{Frob:2016hkx} for a discussion of the graviton propagator in general gauge in Lorentzian de Sitter space. However, this is not the most efficient way forward as we attempt to evaluate loop diagrams. The resulting special functions that control $g_i(z)$ can turn out to be intractable when replacing them inside of integrands.  

The strategy we take here is to find a choice of gauge parameters such that the special functions are as simple as possible. %
To discuss the choice of gauge parameters, it is useful to introduce the following definition    
\begin{equation}
    \omega: = \varepsilon\xi\left[ D\left(1-\frac{2}{\varepsilon\xi}\right) - 2 \left(1 -\frac{1}{\xi}\right)  \right]~.
\end{equation}
The first simplification to \eqref{eq:horrible-mess} comes from selecting $\omega=0$. This choice decouples the ODEs obeyed by $g_{0,1,2}(z)$ from those determining $g_{3,4}(z)$. The system can then be solved explicitly in terms of two types of special functions: the standard ${}_pF_q$ hypergeometric functions, as well as the more involved Kamp\'e-de-F\'eriet (KdF) functions. In this case, the KdF functions have both arguments identical and may be thought of as representing solutions to resonantly forced hypergeometric ODEs. KdF functions are still cumbersome. Surprisingly, we can remove this dependence by taking
\begin{equation}\label{eq:super-gauge}
   \varepsilon= \frac{2D(D-1)}{D^2+D-4}~, \quad {\rm and} \quad    \xi=\frac{D+1}{D-1}~,
\end{equation}
which still complies with $\omega =0$.
The explicit form of each function $g_i(z)$ is displayed in \eqref{eq:solution-g_i-0}-\eqref{eq:solution-g_i-5}, and the verification of the solution is encoded in the ancillary Mathematica file. In constructing this solution and determining the appropriate normalisations, it is key to determine that the propagator $G^{\rho\sigma\lambda'\tau'}(x,y)$ has a singular behaviour at $x\to y$ that respects the delta function appearing in \eqref{eq:graviton-green}. Moreover, no other singularities occur besides when $x=y$.  We have verified explicitly that \eqref{eq:solution-g_i-0}-\eqref{eq:solution-g_i-5} actually has the appropriate singular behaviour in the coincident limit, dictated by the delta function in \eqref{eq:graviton-green}.

For the purpose of evaluating certain loop diagrams, it is more convenient to work with the propagator in the basis \eqref{eq:graviton_split}. With the choice of gauge \eqref{eq:super-gauge}, and using the solution in \eqref{eq:solution-g_i-0}-\eqref{eq:solution-g_i-5}, we find
{\allowdisplaybreaks
\begin{align}\label{eq:gexplicit}
  \mathsf{g}_1(z) &=  \frac{4\,\ell^{2-D}}{D-1} {\cal H}_0'(z)~, \notag\\
    \mathsf{g}_2(z) &=   \frac{\ell^{2-D}}{(D-1)(D-2)}\Biggl[ \left(4-2D(D-3)\right){\cal H}_0(z) + D(1-2z){\cal H}_0'(z) \notag\\*
    &\hspace{5.5cm}+ \frac{(D-3)D+4}{2(D-1)^2} \left( {\cal G}_{\mathfrak{m}}(z) - {\cal H}_0''(z) \right) \Biggr]~, \notag\\
    \mathsf{g}_3(z) &= \frac{\ell^{2-D}}{(D-1)(D-2)}\Biggl[-4(D-4)(D-1){\cal H}_0(z)+2(D-1)(1-2z){\cal H}_0'(z)\\*  
    &\hspace{6.5cm}+ {\cal G}_{\mathfrak{m}}(z) - {\cal H}_0''(z) + \frac{\Gamma (D+1)}{\Gamma \left(\frac{D}{2}\right)(4\pi)^{\frac{D}{2}}}z^2 \Biggr]~, \notag\\
    \mathsf{g}_4(z) &= \ell^{2-D} \left[\frac{(2-3 D) \Gamma (D+1)}{2 D \left(D^2-3 D+2\right) \Gamma \left(\frac{D}{2}\right)(4\pi)^{\frac{D}{2}}}+{\cal H}_0''(z) \right]~, \notag\\
    \mathsf{g}_5(z) &= \frac{\ell^{2-D}}{(D-2)}\Biggl[ (1-2z)(2 (D-3) {\cal H}_0'(z)+(2 z-1) {\cal H}_0''(z) )+ \frac{(D z (2 z-1)+1) \Gamma (D+1)}{(D-1) D \Gamma \left(\frac{D}{2}\right)(4\pi)^{\frac{D}{2}}} \Biggr]~.\notag
\end{align}
}

\noindent This solution depends on two special functions: ${\cal G}_{\mathfrak{m}}(z)$ and ${\cal H}_0(z)$. They are hypergeometric functions, which we normalised as follows  
\begin{equation}
\begin{aligned}\label{eq:Gm-H0}
    {\cal G}_{\mathfrak{m}}(z) &= \frac{\Gamma(\Delta_+)\Gamma(\Delta_-)}{\Gamma(\frac{D}{2})(4\pi)^{\frac{D}{2}}}\hypgeo{\Delta_+}{\Delta_-}{\frac{D}{2}}{z}~,\\
     {\cal H}_0(z) &= \frac{z^3}{6} \frac{\Gamma(D)}{\Gamma\left( \frac{D}{2}+1 \right)(4\pi)^{\frac{D}{2}}}\hypgeopq{3}{2}{1,1,D}{4,\frac{D}{2}+1}{z}~,
\end{aligned}
\end{equation}
with
\begin{equation}
        \Delta_{\pm}=\frac{D-1}{2}\left[ 1\pm\sqrt{\frac{ (D+1) (D+4)}{D(D-3)+4}} \right]~. %
\end{equation}
These satisfy the fundamental ODEs
\begin{equation}
\begin{aligned}\label{eq:fund-ode-graviton}
    z(1-z){\cal H}_0''(z) + \frac{D-4}{2}(1-2z) {\cal H}_0'(z) + 2(D-3){\cal H}_0(z)=& \frac{\Gamma(D)}{\Gamma\left( \frac{D}{2} \right)(4\pi)^{\frac{D}{2}}}\frac{z^2}{2}~, \\
    z(1-z) {\cal G}_{\mathfrak{m}}''(z) +  \frac{D}{2}(1-2 z){\cal G}_{\mathfrak{m}}'(z) + \frac{2 (D-1)^2 D}{D(D-3)+4} {\cal G}_{\mathfrak{m}}(z) =& 0~. 
\end{aligned}
\end{equation}
Notice that we are using for $ {\cal G}_{\mathfrak{m}}(z)$ the same notation as in \eqref{eq:unit-sphere-propagator}. This is because $ {\cal G}_{\mathfrak{m}}(z)$ is the two-point function on the unit round sphere of a massive scalar field with an effective mass 
\begin{equation}\label{eq:eff-mass-grav}
    \mathfrak{m}^2\ell^2 = \Delta_+\Delta_- = -\frac{2(D-1)^2 D}{D(D-3)+4}~.
\end{equation}
Although the mass-squared is negative, $\Delta_\pm$ are nevertheless real parameters. The special function ${\cal H}_0(z)$ is related via derivatives to a scalar field propagator. In particular, we have  
\begin{equation}\label{eq:G0-H0}
    {\cal G}_0(z) = {\cal H}_0''(z)~,
\end{equation}
with ${\cal G}_0(z)$ an appropriately regulated two-point function of a massless scalar field on $S^D$, introduced in \eqref{eq:def-G0}. In a sense, we can think of the graviton propagator as being built from the propagators of a massive scalar field and a massless scalar field.

Throughout this section we have treated the graviton propagator as a normal function; however, as discussed in App.\,\ref{app:distributions}, strictly speaking it is actually a distribution. For any gauge with $\varepsilon \neq 1$, the distinction is not critical, as it turns out that the propagator is a regular distribution (see \eqref{eq:reg-dist-def} for a definition).\footnote{Intuitively, this is because for $\varepsilon \neq 1$ the short-distance behaviour is controlled by the flat space limit. One can easily verify that, as one takes $x\to y$, the propagator behaves like the flat space propagator in \eqref{eq:flat space graviton}-\eqref{eq:flat space coefficients}.} This means that starting from the propagator cast in terms of functions, such as in \eqref{eq:graviton_full_propagator}, we write the regular distribution as
\begin{equation}
    G^{\rho\sigma\lambda'\tau'}_y = \iota G^{\rho\sigma\lambda'\tau'}(x,y)~.
\end{equation}
To emphasise that the left-hand side is a distribution with respect to $y \in S^D$, we have included a subscript---see \eqref{eq:dist-y-param} and \eqref{eq:graviton-prop-space}.
This property is less evident when using the derivative basis in \eqref{eq:graviton_split}.  We have also checked that the map $\iota$ can be passed through the covariant derivatives to write
\begin{multline}
    G^{\rho\sigma\lambda'\tau'}_y = \ell^4 \nabla^{(\rho|}\nabla^{(\lambda'}\left[\sigma^{\tau') | \sigma)} \iota \mathsf{g}_1(z) \right] + \ell^4\nabla^\rho\nabla^\sigma\nabla^{\lambda'}\nabla^{\tau'} \iota \mathsf{g}_2(z) \\+ \ell^2\left[ g^{\lambda'\tau'} \nabla^\rho\nabla^\sigma  + g^{\rho\sigma} \nabla^{\lambda'}\nabla^{\tau'} \right]\iota \mathsf{g}_3(z) 
    + \ell^4\sigma^{\rho(\lambda'} \sigma^{\tau')\sigma} \iota \mathsf{g}_4(z) +  g^{\rho\sigma}g^{\lambda'\tau'} \iota \mathsf{g}_5(z)~,
\end{multline}
thus promoting the normal derivatives to distributional derivatives. This check was done by explicit expansion of the functions $\mathsf{g}_i$ and verifying the appropriate behaviour as $y\to x$.

\section{Graviton propagator: Moga-Skenderis gauge}\label{sec:alpha-0-gauge}

In the previous section, we made use of a choice of gauge for which there are essentially two fundamental ODEs in the graviton equation of motion, given by \eqref{eq:fund-ode-graviton}, and as such, two distinct families of hypergeometric functions appear in our solution for the graviton propagator \eqref{eq:gexplicit}. The equation for $\calG_0$ is that of a massless scalar and fundamental to the graviton, while the equation for the massive propagator $\calG_{\mathfrak{m}}$ is dependent on the gauge parameters $\varepsilon, \xi$. We might therefore ask if there is a choice of gauge fixing for which only $\calG_0$ appears. In fact, such a choice exists and corresponds to that found by Moga and Skenderis in \cite{Moga:2025sqh} for the case of AdS. In our notation, it corresponds to gauge parameters
\begin{equation}\label{eq:gauge-MS}
    \varepsilon = 1~, \qquad\qquad \xi = \frac{D+1}{D-1}~.
\end{equation}
In this section, we will construct the graviton propagator on $S^D$ in this gauge and discuss its properties.  

There is one important complication for the gauge \eqref{eq:gauge-MS}: there is no flat space limit for the propagator for $\varepsilon=1$, as noted below \eqref{eq:gauge-fixing-functional}. If we treat the propagator as a regular function, this issue will manifest as a leading-order divergence of $\ell^4 \theta^{-2-D}$ in the coincident limit, compared to just $\theta^{2-D}$ in gauges with $\varepsilon \neq 1$.\footnote{We recall that the behaviour of $\theta^{2-D}$ to leading order can be inferred from the flat space limit, matching the expressions in \eqref{eq:flat space coefficients}.} This phenomenon also occurs when constructing the propagator of a Proca field: the mass of the field here plays the role of inverse radius, creating the possibility of more divergent terms in the propagator. 

This divergence is, of course, fictitious, and arises from not treating the propagator as a distribution. In the case of the Proca field, the careful construction of the propagator has been recently studied in \cite{Frob:2013qsa,Bandaru:2024qvv}, and a summary is provided in App.\,\ref{app:proca_fields}. In that case, contact terms resolve the spurious divergence, restoring the propagator's expected UV behaviour. The graviton, for gauges with $\varepsilon =1$, requires a similar treatment, which we discuss below.

To treat the graviton propagator formally as a distribution in this gauge, we will split it into two components, 
\begin{equation}\label{eq:MS-propagator}
    G^{\rho\sigma\lambda'\tau'}_y = \iota G_{\text{reg}}^{\rho\sigma\lambda'\tau'}(x,y) + G_{y,\text{con}}^{\rho\sigma\lambda'\tau'}~.
\end{equation}
Here $ G_{\text{reg}}^{\rho\sigma\lambda'\tau'}(x,y)$ is a regular distribution, which in particular will encode the solution to the differential equation \eqref{eq:graviton-green} away from $x=y$. The second term, %
$G_{y,\text{con}}^{\rho\sigma\lambda'\tau'}$, contains measure-zero contact terms comprised of delta functions and their derivatives. 
It is useful to first write the final result for these expressions, and then explain how we arrived at them. Writing $G_{\text{reg}}^{\rho\sigma\lambda'\tau'}(x,y)$ in the same basis as \eqref{eq:graviton_full_propagator},  where
\begin{multline}\label{eq:greg-ms}
    G_{\text{reg}}^{\rho\sigma\lambda'\tau'}(x,y)  = g^{\rm ms}_0(z)\,\ell^4\sigma^{\rho(\lambda'}\sigma^{\tau')\sigma}+
    g^{\rm ms}_1(z)\,\ell^4\sigma^{(\rho}\sigma^{\sigma)(\lambda'} \sigma^{\tau')}+
    g^{\rm ms}_2(z)\,\ell^4\sigma^{\rho}\sigma^{\sigma}\sigma^{\lambda'}\sigma^{\tau'} + \\
    g^{\rm ms}_3(z)\,g^{\rho\sigma}g^{\lambda'\tau'} + 
    g^{\rm ms}_4(z)\,\ell^2\left[g^{\rho\sigma} \sigma^{\lambda'}\sigma^{\tau'} +
     \sigma^{\rho}\sigma^{\sigma} g^{\lambda'\tau'}\right]~,
\end{multline}
for the gauge \eqref{eq:gauge-MS}, the solution to \eqref{eq:graviton-green} for $x\neq y$ reads 
{\allowdisplaybreaks
\begin{align} 
    g^{\rm ms}_0(z) =& \begin{aligned}[t]\label{eq:MS-solution-g_i-0}
        \ell^{2-D}\Biggl[& \frac{(2-3D)\Gamma(D)}{2(D-1)(D-2)\Gamma\left(\frac{D}{2}\right)(4\pi)^{\frac{D}{2}}} \\
        &+\frac{D(1-2  z)}{2(D-2)(D-1)}{\cal G}_0'(z)-\frac{(D-3) D+4}{4 (D-2) (D-1)^3}{\cal G}_0''(z) \Biggr]~,
    \end{aligned} \\
    g^{\rm ms}_1(z) =& \begin{aligned}[t]
        \ell^{2-D}\Biggl[&- \frac{D}{D-2}{\cal G}_0'(z) \\
        &+\frac{D(1-2 z)}{2(D-2)(D-1)}{\cal G}_0''(z)-\frac{(D-3) D+4}{4 (D-2) (D-1)^3}{\cal G}_0'''(z)\Biggr]~,
    \end{aligned} \\
    g^{\rm ms}_2(z) =& \begin{aligned}[t]
        \ell^{2-D}\Biggl[&- \frac{(D+2)}{8(D-2)}{\cal G}_0''(z) \\
        &+\frac{D(1-2 z)}{16(D-2)(D-1)}{\cal G}_0'''(z)-\frac{(D-3) D+4}{32 (D-2) (D-1)^3}{\cal G}_0''''(z)\Biggr]~,
    \end{aligned} \\
    g^{\rm ms}_3(z) =& \begin{aligned}[t]
        \ell^{2-D}\Biggl[&\frac{(D (3 D-7)+6) \Gamma \left(D\right)}{2(D-2) (D-1)^3\Gamma\left( \frac{D}{2} \right)(4\pi)^{\frac{D}{2}}}\\
        &-\frac{D (1-2z)}{2 (D-2) (D-1)^2}{\cal G}_0'(z)-\frac{(D-3) D+4}{8 (D-2) (D-1)^3}{\cal G}_0''(z)\Biggr]~,
    \end{aligned} \\
    g^{\rm ms}_4(z) =& \begin{aligned}[t]\label{eq:MS-solution-g_i-5}
        \ell^{2-D}\Biggl[&\frac{(D ((D-2) D-1)+6)}{8 (D-2) (D-1)^3}{\cal G}_0''(z)-\frac{((D-3) D+4) (1-2z)}{16 (D-2) (D-1)^3}{\cal G}_0'''(z)\Biggr]~.
    \end{aligned}
\end{align}}

\noindent Here ${\cal G}_0(z)$ is the massless propagator defined in \eqref{eq:G0-H0}; see also \eqref{eq:def-G0} and \eqref{eq:diff-G0-Gm}. Note that these are in fact equivalent to the expressions \eqref{eq:solution-g_i-0}-\eqref{eq:solution-g_i-5} in the gauge \eqref{eq:super-gauge} with all of the dependence on $\calG_{\mathfrak{m}}(z)$ removed, that is,
\begin{equation}
    g^{\rm ms}_i(z) = g_i(z)\big|_{\calG_{\mathfrak{m}} =0}
\end{equation}
Having only ${\cal G}_0(z)$ controlling $g^{\rm ms}_i(z) $ is conceptually appealing, since it is a massless field, and computationally convenient, since it is a relatively simple special function. 
This parallels the calculation in \cite{Frob:2017gez}: the solution in a general gauge discussed there is constructed relative to the de Donder gauge, where terms arising from different choices of $\varepsilon$ and $\xi$ appear as additional massive propagators whose mass depends on the choice of gauge parameters. One could argue that the Moga-Skenderis gauge is the simplest choice of gauge on a curved maximally symmetric manifold, and it should be used as a reference relative to other gauges. 

If one inspects the behaviour of $g^{\rm ms}_i(z) $ as $x\to y$, the leading divergence is $\ell^4 \theta^{-2-D}$, which is problematic. The compensation comes from contact terms, encoded in %
$G_{y,\text{con}}^{\rho\sigma\lambda'\tau'}$. Finding them is more laborious, and we will highlight the procedure in the rest of the section. After the dust settles, the form of the contact terms is
\begin{multline}\label{eq:MS_contact_term_reduced}
    G_{y,\text{con}}^{\rho\sigma\lambda'\tau'} =  g^{\rho\sigma}g^{\lambda'\tau'}\Bigl[ \mathsf{f}_0 + \mathsf{f}_1 \nabla^2 \Bigr]\delta^{(D)}_y + \ell^4\Bigl[\mathsf{f}_2 + \mathsf{f}_3 \nabla^2\Bigr] \sigma^{\rho(\lambda'}\sigma^{\tau') \sigma}\delta^{(D)}_y\\*
    + \mathsf{f}_4 \Bigl[ g^{\rho\sigma}\nabla^{(\lambda'}\nabla^{\tau')} + g^{\lambda'\tau'}\nabla^{(\rho}\nabla^{\sigma)} \Bigr]\delta^{(D)}_y + \ell^2\mathsf{f}_5 \nabla^{(\rho|}\nabla^{(\tau'}\left[\sigma^{\lambda')|\sigma)}\delta^{(D)}_y\right]~,
\end{multline}
where the covariant derivative with respect to $y$ is defined to behave on the distribution $\delta^{(D)}_y$ in the natural way in \eqref{eq:d_y-delta}. The coefficients of the individual components are
\begin{equation}
\begin{alignedat}{2}
    \mathsf{f}_0 =& \frac{  D^3 + 7D^2-6D-8}{ (D+2)}\frac{\mathsf{f}}{\ell^2}~, \qquad && \mathsf{f}_1 = - \frac{4 + D(D-3)}{2 (D+2)}\,\mathsf{f}~, \\
    \mathsf{f}_2 =& \frac{-3D^3+3D^2-2D+8}{ (D+2) }\frac{\mathsf{f}}{\ell^2}~, \qquad && \mathsf{f}_3 = 2\mathsf{f}_1~, \\
    \mathsf{f}_4 =& \frac{4 + D(D-3)}{2}\,\mathsf{f}~,\qquad && \mathsf{f}_5 = -4\mathsf{f}_4~,
\end{alignedat}
\end{equation}
with
\begin{equation}
    \mathsf{f}:=\frac{\ell^4}{(D-2) (D-1)^3 (D+4)}~.
\end{equation}
The term %
$G_{y,\text{con}}^{\rho\sigma\lambda'\tau'}$ ensures that the full propagator \eqref{eq:MS-propagator} obeys the defining differential equation \eqref{eq:graviton-green} as $x\to y$. We stress that contact terms are unnecessary in gauges with $\varepsilon\neq 1$, and in particular in the SNCT gauge; this is a subtlety appearing at $\varepsilon=1$. The price we pay for the simplicity of $g^{\rm ms}_i(z)$ is to carry contact terms in loop calculations. 

In the rest of this section, we will outline how we obtained the propagator in the gauge \eqref{eq:gauge-MS}. Constructing $ G_{\text{reg}}^{\rho\sigma\lambda'\tau'}(x,y)$ is a more standard procedure, so our emphasis will be on determining the contact terms that control %
$ G_{y,\text{con}}^{\rho\sigma\lambda'\tau'} $. This requires some careful treatment of distributions on a curved background, and we delegate some definitions and properties of distributions on $S^D$ to App.\,\ref{app:distributions}.

\subsection{Derivation}\label{sec:MS-derivation}
As the propagator in this gauge takes a substantially more complicated form, we briefly outline the procedure for deriving the above result. The approach is as follows: we first of all write down the most general possible form for both the regular and contact parts of the propagator, leaving unfixed any unknown constants. Secondly, we evaluate both %
$D_{\mu\nu\rho\sigma}G_{y,\text{con}}^{\rho\sigma\lambda'\tau'}$ and $D_{\mu\nu\rho\sigma}\iota G_{\text{reg}}^{\rho\sigma\lambda'\tau'}$ against a suitable test function. Finally, we will substitute these results into the Green's function equation \eqref{eq:graviton-green} itself. Imposing the delta function source will fix the remaining constants.

In this portion, we will also work predominantly with the bitensors $\theta^\mu$ and $\Lambda^{\mu\nu'}$ over the $\sigma^\mu$ and $\sigma^{\mu\nu'}$ basis. This is because it is simpler to manipulate $\Lambda^{\mu\nu'}$ in the coincident limit, relative to $\sigma^{\mu\nu'}$. The resulting expression in the $\theta^\mu$ and $\Lambda^{\mu\nu'}$ basis can then be systematically expressed in the $\sigma^\mu$ and $\sigma^{\mu\nu'}$ basis as reported in \eqref{eq:greg-ms} and \eqref{eq:MS_contact_term_reduced}.

\paragraph{Ans\"atze:} To write the simplest possible ansatz for the propagator as a distribution, we will wish to use the same symmetry properties as in the SNCT gauge. Maximal symmetry is simple: we construct all possible terms using only symmetric bitensors and covariant derivatives. Swap symmetry ($x \leftrightarrow y$) is more challenging: as a distribution $\delta^{(D)}_y$ does not have an $x$ parameter. Nonetheless, in App.\,\ref{app:distribution_symmetry} we show how it is possible to define this, and use the self-adjointness of $D_{\mu\nu\rho\sigma}$ to prove that it applies to $G^{\rho\sigma\lambda'\tau'}_y$.

To write down the most general possible form for the regular part of the propagator, we solve the ODE
\begin{equation}\label{eq:regular_eq}
    D_{\mu\nu\rho\sigma}G_{\text{reg}}^{\rho\sigma\lambda'\tau'}(x,y) = 0
\end{equation}
away from the coincident point. As in the SNCT gauge, symmetry allows us to write the solution in the form \eqref{eq:graviton_full_propagator} and we obtain a system of six highly overdetermined ODEs for five scalar functions. In fact, through matrix methods\footnote{We made use of the SageMath package ore\_algebra  \cite{KauersJaroschekJohansson:2013Ore}.} it is possible to reduce this to a single fourth-order ODE; of the four solutions, only two have smooth behaviour at the antipodal point, and we can write
\begin{equation}
    G_{\text{reg}}^{\rho\sigma\lambda'\tau'}(x,y) = C_1 G_{1}^{\rho\sigma\lambda'\tau'}(x,y) + C_2 G_{2}^{\rho\sigma\lambda'\tau'}(x,y)~,
\end{equation}
where $G_{1}^{\rho\sigma\lambda'\tau'}$ and $G_{2}^{\rho\sigma\lambda'\tau'}$ are known expressions in terms of $\calG_0(z)$ and $C_1,C_2$ are constants of integration to be fixed later.

To find an appropriate ansatz for the contact terms, we first note that the coincident limit of our $G_{\text{reg}}^{\rho\sigma\lambda'\tau'}$ ansatz diverges as $\ell^4 \theta^{-2-D}$. Comparing how this behaves under a rescaling $\theta \to \lambda \theta$ with the delta distribution, we see that %
$G_{y,\text{con}}^{\rho\sigma\lambda'\tau'}$ may contain both delta distributions and their second derivatives. Again, we use symmetry properties to write a basis of just six possible structures
\begin{multline}\label{eq:MS_contact_term_Lambda}
    G_{y,\text{con}}^{\rho\sigma\lambda'\tau'} = g^{\rho\sigma}g^{\lambda'\tau'} \left( \mathsf{f}_0 + \mathsf{f}_1 \nabla^2 \right)\delta^{(D)}_y + \Lambda^{\rho(\lambda'}\Lambda^{\tau') \sigma}(\mathsf{f}_2 + \mathsf{f}_3 \nabla^2)\delta^{(D)}_y \\*
    + \mathsf{f}_4 \left( g^{\rho\sigma}\nabla^{(\lambda'}\nabla^{\tau')} + g^{\lambda'\tau'}\nabla^{(\rho}\nabla^{\sigma)} \right)\delta^{(D)}_y + \mathsf{f}_5 \nabla^{(\rho|}\nabla^{(\tau'}\left[\Lambda^{\lambda')|\sigma)}\delta^{(D)}_y\right]~.
\end{multline}
This is equivalent to \eqref{eq:MS_contact_term_reduced} upon recognising that the delta distribution imposes coincidence, where the identities $\ell^2 \sigma^{\mu\nu'}\lvert_{x=y} = \Lambda^{\mu\nu'}\lvert_{x=y}$ and $\nabla_\mu \Lambda^{\rho\sigma'} \lvert_{x=y} = \nabla_{(\mu}\nabla_{\nu)} \Lambda^{\rho\sigma'} \lvert_{x=y} = 0$ hold.

\paragraph{Application to a test function:} We now wish to evaluate $D_{\mu\nu\rho\sigma}G^{\rho\sigma\lambda'\tau'}_y$, and to do this we must integrate against a test function $\phi^{\mu\nu}(x)$. By the definition of a linear operator on a distribution
\begin{equation}
    \langle D_{\mu\nu\rho\sigma} G^{\rho\sigma\lambda'\tau'}_y, \phi^{\mu\nu} \rangle = \langle G^{\rho\sigma\lambda'\tau'}_y,  D^T_{\mu\nu\rho\sigma} \phi^{\mu\nu} \rangle ~,
\end{equation}
where the adjoint is defined in App. \ref{app:distributions}. As a self-adjoint operator, we also have
\begin{equation}
    \langle D_{\mu\nu\rho\sigma} G^{\rho\sigma\lambda'\tau'}_y, \phi^{\mu\nu} \rangle = \langle G^{\rho\sigma\lambda'\tau'}_y,  D_{\rho\sigma\mu\nu} \phi^{\mu\nu} \rangle~.
\end{equation}
To make progress with the regular part, we use the definition of a regular distribution \eqref{eq:reg-dist-def} to write an improper integral
\begin{equation}
    \langle D_{\mu\nu\rho\sigma} \iota G_{\text{reg}}^{\rho\sigma\lambda'\tau'}, \phi^{\mu\nu} \rangle = \lim_{\epsilon \to 0} \sideset{}{_{x}}{\int}_{\theta>\epsilon} G_{\text{reg}}^{\rho\sigma\lambda'\tau'}(x,y)  D_{\rho\sigma\mu\nu} \phi^{\mu\nu} (x)~.
\end{equation}
This is a convergent improper integral with a fixed point $y$ and an integration over a point $x \in S^D$ with a small geodesic ball about $y$ excised. Integrating by parts, we find that \eqref{eq:regular_eq} kills the bulk part of the integral, leaving only surface terms
\begin{equation}\label{eq:graviton edge distribution}
\begin{aligned}
    \langle D_{\mu\nu\rho\sigma} \iota G_{\text{reg}}^{\rho\sigma\lambda'\tau'}, \phi^{\mu\nu} \rangle = \lim_{\epsilon\to0}\int_{\theta=\epsilon}\dd{\Sigma_x} \Biggl[& -g^{\alpha\beta}g_{\rho(\mu}g_{\nu)\sigma} + \frac{3-D}{1+D}g^{\alpha\beta}g_{\rho\sigma}g_{\mu\nu}
    + \frac{4}{1+D} g^{\beta}_{\ (\sigma} g_{\rho)(\mu}g^{\alpha}_{\ \nu)} \\
    &-\frac{3-D}{1+D}\left( g^{\alpha}_{\ (\rho}g^{\beta}_{\ \sigma)}g_{\mu\nu} + g_{\rho\sigma} g^{\alpha}_{\ (\mu}g^{\beta}_{\ \nu)}  \right)\Biggr] \\
    \times &\left(\theta_{\alpha}\nabla_{\beta}G_{\text{reg}}^{\rho\sigma\lambda'\tau'}\phi^{\mu\nu}(x) - \theta_\beta G_{\text{reg}}^{\rho\sigma\lambda'\tau'}\nabla_{\alpha}\phi^{\mu\nu}(x) \right)~,
\end{aligned}
\end{equation}
with $\dd{\Sigma_x}$ the induced measure on the boundary of the excised ball of geodesic radius $\epsilon$, and $-\theta^\alpha$ the outward pointing normal. Finally, we expand $\phi$ in a Taylor series about the origin and evaluate those terms divergent enough in $\theta$ that they don't vanish when the limit as $\epsilon \to 0$ is taken. In particular, it is easiest to first parallel transport the indices of $\phi$ to $y$, and then expand $\tilde\phi^{\mu'\nu'}(x,y) = \Lambda^{\ \mu'}_{\mu}\Lambda^{\ \nu'}_{\nu}\phi^{\mu\nu}(x)$ as a scalar in $x$ by
\begin{equation}\label{eq:phi_expansion}
\begin{aligned}
    \tilde \phi^{\mu'\nu'}(x,y) = \sum_{n=0}^\infty \frac{1}{n!} \theta^n \prod_{i=1}^n ( -\theta^{\mu_i'}) \left.\left[ \left(\prod_{i=1}^n \Lambda^{\mu_i}_{\ \ \mu_i'}\nabla_{\mu_i} \right)\tilde \phi^{\mu'\nu'}(x,y)\right]\right|_{x=y}~.
\end{aligned}
\end{equation}
The final result can be written in terms of just $C_i$, the metric and the Taylor expansion coefficients
\begin{equation}
     \Bigl[  \phi_{\mu\nu} \Bigr]\Big|_{x=y}~,\qquad\qquad\Bigl[  \nabla_{\alpha}\nabla_{\beta}\phi_{\mu\nu}\Bigr]\Big|_{x=y}~,\qquad\qquad\Bigl[ \nabla_{\alpha}\nabla_{\beta}\nabla_{\gamma}\nabla_{\delta}\phi_{\mu\nu} \Bigr]\Big|_{x=y}~.
\end{equation}
For the contact terms, the evaluation is even more straightforward. We use the definition of derivatives acting on a distribution to rewrite %
$\langle D_{\mu\nu\rho\sigma} G_{y,\text{con}}^{\rho\sigma\lambda'\tau'}, \phi^{\mu\nu} \rangle$ entirely in terms of the delta distribution and find a result again in terms of $\phi$ and its derivatives evaluated at coincidence, now with coefficients given by the metric and $\mathsf{f}_i$. Finally, we combine the contact and regular results and use the Ricci identity to symmetrise all derivatives, obtaining a final answer of the schematic form
\begin{multline}\label{eq:MS_final}
    \langle D_{\mu\nu\rho\sigma} G_{y}^{\rho\sigma\lambda'\tau'}, \phi^{\mu\nu} \rangle = \Bigl[ (M_1)^{\mu\nu\lambda'\tau'} \phi_{\mu\nu} + (M_2)^{\alpha\beta\mu\nu\lambda'\tau'} \nabla_{(\alpha}\nabla_{\beta)}\phi_{\mu\nu} \\+ (M_3)^{\alpha\beta\gamma\delta\mu\nu\lambda'\tau'} \nabla_{(\alpha}\nabla_{\beta}\nabla_{\gamma}\nabla_{\delta)}\phi_{\mu\nu} \Bigr]\Big|_{x=y}~,
\end{multline}
with $M_i$ bitensors on $S^D$ whose components at coincidence depend on $C_i$, $\mathsf{f}_i$ and the metric. 

\paragraph{Imposing the source:} Finally we note that if we apply the distributional equation \eqref{eq:graviton-green} to a test function we should find
\begin{equation}
    \langle D_{\mu\nu\rho\sigma} G_{y}^{\rho\sigma\lambda'\tau'}, \phi^{\mu\nu} \rangle = \langle  \Lambda_{\mu}^{\ (\lambda'}\Lambda_{\nu}^{\ \tau')} \delta^{(D)}_y , \phi^{\mu\nu} \rangle =  \Bigl[  \Lambda_{\mu}^{\ (\lambda'}\Lambda_{\nu}^{\ \tau')}  \phi^{\mu\nu} \Bigr]\Big|_{x=y}=\phi^{\lambda'\tau'}(y)~.
\end{equation}
Matching this condition to \eqref{eq:MS_final} gives us the 12 overdetermined constraints 
\begin{equation}
    (M_3)^{\alpha\beta\gamma\delta\mu\nu\lambda'\tau'} = 0~, \qquad\qquad (M_2)^{\alpha\beta\mu\nu\lambda'\tau'} = 0~, \qquad\qquad (M_1)^{\mu\nu\lambda'\tau'} = \Lambda^{\mu(\lambda'}\Lambda^{\nu\tau')}~,
\end{equation}
on $\mathsf{f}_i$ and $C_i$. Fortunately, there is a unique solution which we report in \eqref{eq:MS-solution-g_i-0}-\eqref{eq:MS-solution-g_i-5} and \eqref{eq:MS_contact_term_reduced}.

\section{Ghost fields}\label{sec:ghost-propagator}

Finally, we turn to the construction of the propagator for the ghost fields $c^\mu$ and $b^\mu$, focusing on the SNCT and Moga-Skenderis gauges. The quadratic action is given in \eqref{eq:grav-ghost-free-actions}, which reads
\begin{equation}\label{eq:action-gh}
    S_{\rm gh}^{(0)} =  -\int_x \,b^{\mu}\, D^{\mathrm{gh}}_{\mu\nu} \, c^\nu~,
\end{equation}
where the second-order differential operator is
\begin{equation}\label{eq:ghost_op}
\begin{aligned}
    D^{\mathrm{gh}}_{\mu\nu} :=& -g_{\mu\nu}\nabla^2 - \left(1-\frac{2}{\varepsilon}\right)\nabla_\mu\nabla_\nu - \frac{D-1}{\ell^2}g_{\mu\nu} \\
    =& -g_{\mu\nu}\nabla^2 +\frac{2}{\varepsilon}\nabla_{\mu}\nabla_{\nu} - \nabla_{\nu}\nabla_{\mu}~.
\end{aligned}
\end{equation}
The corresponding two-point function for the ghost fields is defined as
\begin{equation}\label{eq:ghostbraket}
G^{\text{gh}}_{\mu\nu'}(x,y):=\Braket{b_{\mu}(x)c_{\nu'}(y)}_{0}=\frac{\int\mathcal{D}'(b,c)\,b_{\mu}(x)c_{\nu'}(y)e^{-S^{(0)}_{\text{gh}}[b,c;g]}}{\int\mathcal{D}'(b,c)\,e^{-S^{(0)}_{\text{gh}}[b,c;g]}}~.
\end{equation}
 For this propagator, the procedure parallels in many ways the discussion of the massive scalar field in Sec.\,\ref{sec:scalar-propagator} and the graviton in Sec.\,\ref{sec:graviton-propagator}. In particular, we will impose the same regularity and singularity conditions on the components of $G^{\mathrm{gh}}_{\mu\nu'}(x,y)$ and require that this propagator is a maximally symmetric bitensor. However, we have two features we would like to highlight.

First is the ODE that ghost fields satisfy. In many ways, $G^{\mathrm{gh}}_{\mu\nu'}(x,y)$ will resemble a Proca field, with a particular mass, but there are also differences.
The Faddeev-Popov determinant \eqref{eq:FP-det} that gives rise to the effective path integral does not include zero modes of the gauge fixing condition; these are the primes in the measure in \eqref{eq:ghostbraket}. This implies that we should remove potential normalisable zero modes associated with $ D^{\mathrm{gh}}_{\mu\nu}$; in the case of $S^D$, these zero modes are the Killing vectors of the round sphere \cite{Faizal:2008ns,GibbonsHiguchiLima:2021GhostZeroModes}. For this reason, the appropriate PDE for the propagator of ghost fields reads 
\begin{equation}\label{eq:greens-ghost}
    D^{\mathrm{gh}}_{\mu\nu}\, G^{\nu\rho'}_{\mathrm{gh}}(x,y)  = \Lambda^{\rho'}_{\ \mu}  \delta_g^{(D)}(x,y)- (\Pi^{\mathrm{KV}})^{\rho'}_{\ \mu}(x,y)~.
\end{equation}
The bitensor $(\Pi^{\mathrm{KV}})_{\mu\nu'}(x,y)$ removes the Killing vector subspace, that is,
\begin{equation}
    \begin{aligned}
	(\Pi^{\mathrm{KV}})_{\mu\nu'}(x,y)
	&:=
	\sum_i \zeta^{(i)}_\mu(x)\zeta^{(i)}_{\nu'}(y)\\
	&\ = \frac{(D+1)\ell^2}{2 \text{Vol}(S^D)}(\sigma\, \sigma_{\mu\nu'}-\sigma_\mu \sigma_{\nu'}) = \frac{\ell^{2-D}}{(4 \pi)^{\frac{D}{2}}}\frac{(D+1)\Gamma(D)}{2\Gamma\left(\frac{D}{2}\right)}(\sigma\, \sigma_{\mu\nu'}-\sigma_\mu \sigma_{\nu'}) ~,
    \end{aligned}
\end{equation}
where $\zeta^{(i)}$ are the Killing vectors of $S^D$, complying with
\begin{equation}
    \int_x \,g^{\mu\nu}\zeta^{(i)}_\mu\zeta^{(j)}_\nu =\delta^{ij}~.
\end{equation}
In addition to modifying the differential equation, a requirement from the  definition of the path integral is that the ghost propagator is itself orthogonal to the Killing vector subspace, 
\begin{equation}\label{eq:Killing-orthog}
    \int_y G_{\mathrm{gh}}^{\nu\rho'}(x,y) \left( \Pi^{\mathrm{KV}} \right)_{\rho' \sigma''}(y,w) = 0~.
\end{equation}
This will be used to further fix the final form of the propagator.

The second feature is more mundane: it is the relation between the ghost and graviton propagators, which arises as a byproduct of the BRST condition \eqref{eq:brst-consistency-propagators}. 
The relation reads 
\begin{align}\label{eq:BRSTrelation}
   \left({\nabla}^{\lambda} G_{\lambda\mu\nu'\rho'}
    - \frac{1}{\varepsilon}\,{g}^{\alpha\beta}\,{\nabla}_{\mu}
    G_{\alpha\beta\nu'\rho'}\right)
    +
    \frac{\xi}{2}\,\left( {\nabla}_{\nu'}\,G^{\mathrm{gh}}_{\mu\rho'}
    \;+\;
    {\nabla}_{\rho'}\,G^{\mathrm{gh}}_{\mu\nu'}\right) =0\,.
\end{align}
This is a very useful identity. In addition to being a consistency check for the propagators, the BRST identity \eqref{eq:BRSTrelation} can also be used to infer $G^{\mathrm{gh}}_{\mu\rho'}$. Inserting  $G_{\lambda\mu\nu'\rho'}$ on the left-hand side gives a simpler first-order equation for $G^{\mathrm{gh}}_{\mu\rho'}$. Any undetermined pieces are fixed by demanding \eqref{eq:greens-ghost} and \eqref{eq:Killing-orthog}.

\subsection{SNCT gauge}

The choice of gauge parameters in this gauge is given by \eqref{eq:super-gauge}. Since it has a flat space limit, we do not expect any contact terms: the propagator is a regular distribution, implying that for the purpose of solving the PDEs it can be treated as a function. 
We will therefore write 
\begin{equation}\label{eq:Ggh-final}
    G_{\mathrm{gh}}^{\nu\rho'} = h_1(z)\ell^2\sigma^{\nu\rho'} + h_2(z)\ell^2\sigma^\nu \sigma^{\rho'} + h_c \left( \Pi^{\mathrm{KV}} \right)^{\nu\rho'}(z)~,
\end{equation} 
with $h_c$ a constant. Solving for \eqref{eq:greens-ghost} in the SNCT gauge, we find
\begin{equation}
\begin{aligned}\label{eq:Ggh-final-components}
    h_1(z) = \ell^{2-D}\Bigg[ &-\frac{D-1}{2}(1-2z){\cal G}_0(z)\\ 
    &-\left(\frac{1}{4(D-1)} + z(1-z)\right){\cal G}_0'(z)+ \frac{1}{4(D-1)}{\cal G}_{\mathfrak{m}}'(z)\Bigg] ~, \\
    h_2(z) = \ell^{2-D}\Bigg[ &-\frac{D-1}{2}{\cal G}_0(z) + \frac{1}{4}(1-2z){\cal G}_0'(z) \\
    &\hspace{0.5cm}- \frac{1}{8(D-1)}{\cal G}_0''(z) +\frac{1}{8(D-1)}{\cal G}_{\mathfrak{m}}''(z) \Bigg]~,
\end{aligned}
\end{equation}
where ${\cal G}_{\mathfrak{m}}$ and ${\cal G}_0$ are defined in \eqref{eq:Gm-H0} and \eqref{eq:G0-H0}. We emphasise that the propagator \eqref{eq:Ggh-final}-\eqref{eq:Ggh-final-components} complies correctly with \eqref{eq:greens-ghost}, with the zero modes removed and the appropriate coincident limit. The BRST identity \eqref{eq:BRSTrelation} is also in compliance with the gauge \eqref{eq:super-gauge} and the corresponding graviton propagator.

Had we defined the ghost propagator purely by the Green's function equation \eqref{eq:greens-ghost}, the constant $h_c$ in \eqref{eq:Ggh-final} would remain undetermined and represent an ambiguity through the addition of a bitensor in the kernel of $D^{\mathrm{gh}}_{\mu\nu}$. However, we can use \eqref{eq:Killing-orthog} to fix this constant. 
Evaluating the integral in \eqref{eq:Killing-orthog} for $x=w$, and contracting $\nu$ with $\sigma''$ fixes
\begin{equation}\label{eq:Ggh-final-constant}
    h_c = -\frac{\ell^2}{2 (D+1)} \left(\frac{2}{D-1}+\frac{2}{D+1}+2 \psi(D-1)+2 \gamma -1\right)~,
\end{equation}
where $\psi$ is the digamma function and $\gamma$ is the Euler-Mascheroni constant.

\subsection{Moga-Skenderis gauge}

In the Moga-Skenderis gauge, where $\varepsilon=1$, the ghost operator \eqref{eq:ghost_op} exactly becomes the Proca operator \eqref{eq:Proca_op} with a mass
\begin{equation}
    \ell^2 m^2 = -2(D-1)~.
\end{equation}
Nonetheless, we cannot directly apply the result from App.\,\ref{app:proca_fields}, because it is ill-defined for this value of the mass. This is precisely due to the zero modes, which affect the ghost propagator, and we can see this by taking a limit. We define
\begin{equation}
    \ell^2m^2 = -2(D-1) + \delta m~, 
\end{equation}
and expand the scalar propagator $\calG_{M}(z)$ in \eqref{eq:GM-proca}, governing the Proca propagator, in terms of the effective mass \eqref{eq:effective_mass} as a power series in $\delta m$:
\begin{align}
\calG_{M}(z) &= \frac{\Gamma(D)}{\Gamma\left(\frac{D}{2}\right)(4\pi)^{\frac{D}{2}}}(1-2z)\left[ -\frac{D+1}{\delta m} + \psi(D) + \gamma - 1 + \frac{1}{D+1} \right] \nn\\
&\quad + \left[ (1-D)(1-2z)\calG_0(z) - 2z(1-z)\calG_0'(z) \right] + \mathcal{O}(\delta m) \nonumber\;.
\end{align}
Replacing this limit in the Proca propagator \eqref{eq:Proca-propagator}-\eqref{eq:Proca-terms}, we find that (in distribution notation) the propagator becomes
\begin{align}
G_{y,\mathrm{Proca}}^{\nu\rho'} &= \iota G_{\text{reg}}^{\nu\rho'}(x,y) + G_{y,\text{con}}^{\nu\rho'} + \mathcal{O}(\delta m)  \nonumber\;.
\end{align}
The regular part takes the form
\begin{equation}
    G_{\text{reg}}^{\nu\rho'} = h_c \left( \Pi^{\mathrm{KV}} \right)^{\nu\rho'}(z) + h^{\rm ms}_1(z)\ell^2\sigma^{\nu\rho'} + h^{\rm ms}_2(z)\ell^2\sigma^\nu \sigma^{\rho'}~,
\end{equation}
where
\begin{equation}
\begin{aligned}\label{eq:MSgh-components}
    h^{\rm ms}_1(z) = \ell^{2-D}\Bigg[ &-\frac{D-1}{2}(1-2z)\calG_0(z) - \left(  \frac{1}{4(D-1)}+z(1-z)\right)\calG_0'(z)\Bigg] ~, \\
    h^{\rm ms}_2(z) = \ell^{2-D}\Bigg[ & - \frac{1}{2}(D-1)\calG_0(z) + \frac{1}{4}(1-2z)\calG_0'(z) - \frac{1}{8(D-1)}\calG_0''(z) \Bigg]~,
\end{aligned}
\end{equation}
and
\begin{align}
h_c &= \frac{\ell^2}{\delta m} - \frac{\ell^2}{2(D+1)}(2\psi(D)+2\gamma-1+\frac{2}{D+1}) \nonumber\;.
\end{align}
The contact term also follows directly from the Proca propagator as
\begin{equation}
     G^{\nu\rho'}_{y,\text{con}} = -\frac{\ell^4}{2D(D-1)}\sigma^{\nu\rho'}\delta^{(D)}_y~.
\end{equation}
We now see that precisely because the divergence of the Proca propagator at this mass is due to the zero modes, it is not an obstruction. The differential operator has gained a non-trivial kernel and we are allowed to shift $h_c$ by a constant value, removing the divergent term. In particular we can fix $h_c$ as in the SNCT gauge by imposing \eqref{eq:Killing-orthog} to find\footnote{Note that in imposing \eqref{eq:Killing-orthog} it is important to also include the contribution from %
$G^{\nu\rho'}_{y,\text{con}}$.}
\begin{equation}
    h^{\rm ms}_c = -\frac{\ell^2}{2 (D+1)} \left(\frac{2}{D-1}+\frac{2}{D+1}+2 \psi(D-1)+2 \gamma -1\right)~.
\end{equation}
Hence the ghost propagator in the Moga-Skenderis gauge reads
\begin{equation}\label{eq:MS-gh-final}
   G_{y,\mathrm{gh}}^{\nu\rho'} = \iota G_{\text{reg}}^{\nu\rho'}(x,y) + G_{y,\text{con}}^{\nu\rho'}~,
\end{equation}
with
\begin{equation} \label{eq:MS-gh-final-comp}
    G_{\text{reg}}^{\nu\rho'} = h^{\rm ms}_c \left( \Pi^{\mathrm{KV}} \right)^{\nu\rho'}(z) + h^{\rm ms}_1(z)\ell^2\sigma^{\nu\rho'} + h^{\rm ms}_2(z)\ell^2\sigma^\nu \sigma^{\rho'}~.
\end{equation}
As with the graviton propagator, we find that the regular part of the ghost propagator in this gauge is equivalent to the SNCT gauge propagator with all the dependence on $\calG_{\mathfrak{m}}(z)$ removed. That is,
\begin{equation}
    h^{\rm ms}_i(z) = h_i(z)\big|_{\calG_{\mathfrak{m}} =0}~,
\end{equation}
with $h_i(z)$ given in \eqref{eq:Ggh-final-components}, \eqref{eq:Ggh-final-constant}.

Either by evaluation against a test function, or by comparison with the Proca propagator for which this is a limiting case, we can confirm that \eqref{eq:MS-gh-final}-\eqref{eq:MS-gh-final-comp} satisfies the fundamental ODE \eqref{eq:greens-ghost}. To check the BRST relation \eqref{eq:BRSTrelation}, we must again be careful of the distinction between normal derivatives and distributional derivatives. Using evaluation against a test function, we determine that for the ghost propagator
\begin{equation}
\begin{aligned}
        \nabla^{\rho'} \iota G_{\text{reg}}^{\mu\sigma'} =& \iota \nabla^{\rho'} G_{\text{reg}}^{\mu\sigma'} + \frac{\ell^2}{2D(D+2)(D-1)}\left(D g^{\lambda\mu}g^{\rho'\sigma'}  -2\Lambda^{\lambda\rho'}\Lambda^{\mu\sigma'} + D \Lambda^{\lambda\sigma'}\Lambda^{\mu\rho'}\right)\nabla_{\lambda}\delta^{(D)}_y~, \\
\end{aligned}
\end{equation}
and for the graviton
\begin{equation}
\begin{aligned}     
        \nabla_\lambda \iota G_{\text{reg}}^{\lambda\mu\rho'\sigma'} =& \iota \nabla_\lambda G_{\text{reg}}^{\lambda\mu\rho'\sigma'} + \frac{(D+1)\ell^2}{2(D-1)^2(D+2)}\left( g^{\lambda\mu}g^{\rho'\sigma'} - D \Lambda^{\lambda(\rho'}\Lambda^{\sigma')\mu} \right)\nabla_{\lambda}\delta^{(D)}_y \\
        -&\frac{(D^3-2D^2+D+4)\ell^4}{12(D-2)(D-1)^3(D+2)(D+4)} \\
        \times&\left( 6g^{\alpha\beta}g^{\gamma\mu}g^{\rho'\sigma'}-6(D+2)g^{\alpha\mu}\Lambda^{\beta(\rho'}\Lambda^{\sigma')\gamma} + 12g^{\alpha\beta}\Lambda^{\gamma(\rho'}\Lambda^{\sigma')\mu} \right)\nabla_{(\alpha}\nabla_{\beta}\nabla_{\gamma)}\delta^{(D)}_y~, \\
        g_{\alpha\beta}\nabla^{\mu}\iota G_{\text{reg}}^{\alpha\beta\rho'\sigma'} =& \iota  g_{\alpha\beta}\nabla^{\mu}G_{\text{reg}}^{\alpha\beta\rho'\sigma'}~,
\end{aligned}
\end{equation}
where $G_{\text{reg}}$ refers to the regular part of either the graviton or ghost propagator based on the number of indices. From this, we can directly verify that \eqref{eq:BRSTrelation} holds.

\section*{Acknowledgements}
We thank Dionysios Anninos, Priyesh Chakraborty, Frederik Denef, Gaston Giribet, Varun Lochab, and Kamran Salehi Vaziri for helpful discussions. We also thank Radu Moga and Kostas Skenderis for discussions related to \cite{Moga:2025sqh}. 
This work has been partially supported by STFC consolidated grant ST/X000664/1. The work of BK is supported by the European Union under the Marie-Skłodowska-Curie Action SS3DG (grant number 101277998). AL was supported in part by the Stanford Science Fellowship, NSF grant PHY-2310429, U.S. Department of Energy grant DE-SC0026143, and Simons Foundation grants (926198, DS, 507021 ES). JRF is supported by FNRS MISU grant 40024018 ``Pushing horizons in Black hole Physics.''

\paragraph{Statement of AI usage:}
Claude Sonnet 5.5 was used to develop and organise some aspects of the calculations in this paper, in particular Sec.\,\ref{sec:MS-derivation}. However, we then performed all calculations explicitly by hand or using a computer algebra system.

\appendix

\section{Conventions}\label{app:conventions}

In this appendix, we collect some of the basic conventions used throughout. For the majority of our analysis, the background metric is a $D$-dimensional round sphere, $S^D$, of radius $\ell$. The round metric is taken to be $g_{\mu\nu}(x)$ in some unspecified set of coordinates. The Riemann tensor, Ricci tensor and Ricci scalar are, respectively,
\begin{equation}
    R_{\mu\nu\rho\sigma} = \frac{g_{\mu\rho}g_{\nu\sigma} - g_{\mu\sigma}g_{\nu\rho} }{\ell^2}~,\qquad R_{\mu\nu} = \frac{D-1}{\ell^2}g_{\mu\nu}~, \qquad R = \frac{D(D-1)}{\ell^2}~.
\end{equation}
The relationship between the cosmological constant, $\Lambda$, and the radius of the round sphere is 
\begin{equation}
     \Lambda = \frac{(D-1)(D-2)}{2\ell^2}~.
\end{equation}
It is also useful to record how covariant derivatives are exchanged on $S^D$ as follows,
\begin{equation}
    \nabla_\mu \nabla_\nu T_{\rho_1 \ldots \rho_n} = \nabla_\nu \nabla_\mu T_{\rho_1 \ldots \rho_n} + \sum_i\frac{1}{\ell^2}\left[g_{\rho_i \mu}T_{\rho_1 \ldots \nu \ldots \rho_n}-g_{\rho_i \nu}T_{\rho_1 \ldots \mu \ldots \rho_n}\right]~.
\end{equation}

We will use the shorthand notation for integrals over $S^D$, 
\begin{equation}
    \int_x:=\int_{S^D}d^Dx\,\sqrt{g(x)} ~, \qquad \int_{x,y}:=\int_x\int_y~.
\end{equation}
Throughout, we will be using the delta function density defined as
\begin{equation}
     \int_y \delta_g^{(D)}(x,y)F(y)=F(x)~.
\end{equation}
Alternatively,
\begin{equation} \label{eq:def-delta}
    \delta_g^{(D)}(x,y) = \frac{1}{\sqrt{g(x)}}\,\delta^{(D)}(x-y)~,
\end{equation}
with $\delta^{(D)}(x-y)$ the standard Dirac delta function in $D$-dimensions.

Our convention on the symmetrisation of tensors is as follows. Parentheses denote weight-one symmetrisation, i.e., $T_{(\mu\nu)}=\frac12(T_{\mu\nu}+T_{\nu\mu})$.  When two pairs of parentheses
appear, each pair is symmetrised independently; for example
\begin{align}
    A_{(\mu\nu)(\rho'\sigma')}
    =
    \frac14\left(
    A_{\mu\nu\rho'\sigma'}
    +A_{\nu\mu\rho'\sigma'}
    +A_{\mu\nu\sigma'\rho'}
    +A_{\nu\mu\sigma'\rho'}
    \right)~.
\end{align}

\section{\boldmath More on propagators on \texorpdfstring{$S^D$}{Sphere}}\label{app:propagators}

In this appendix, we provide further details on the massive scalar, graviton and Proca propagators on $S^D$. We use the Proca propagator to construct the ghost propagator in the Moga–Skenderis gauge.

\subsection{Massive scalar field}\label{sec:scalar-propagator}

The Green's function of a massive scalar field $\phi$ of mass $m$ on $S^D$ is defined by the two-point function
\begin{equation}\label{eq:def-scalar-G}
G(x,y):=\braket{\phi(x)\phi(y)}_0=\frac{\int\mathcal{D}\phi\,\phi(x)\phi(y)e^{-S^{(0)}_{\text{KG}}[\phi;g]}}{\int\mathcal{D}\phi\,e^{-S^{(0)}_{\text{KG}}[\phi;g]}}\,,
\end{equation}
where $S^{(0)}_{\text{KG}}[\phi;g]$ is the ordinary Klein-Gordon kinetic action with background metric $g$ for a scalar field of mass $m$. The Green's function obeys the differential equation
\begin{equation}\label{eq:scalarGreenEOM}
     (-\nabla_x^2 + m^2)G(x,y) = \delta_g^{(D)}(x,y)~.
\end{equation}
Here $\delta_g^{(D)}(x,y)$ is the delta function density defined in \eqref{eq:def-delta}. 
Since the path integral is invariant under the global symmetries of the sphere, the Green's function must also be invariant. This implies that $G(x,y)$ depends only on the geodesic distance $$0\leq \theta(x,y)\leq \pi\ell$$ between the two insertion points:
\begin{equation}
    G(x,y)= G(\theta)~.
\end{equation}
It will be convenient to introduce two additional variables associated with the geodesic: $\sigma(x,y)$ and $z(x,y)$ as defined in \eqref{eq:geodesic-sigma} and \eqref{eq:geodesic-z}. For this reason, we will write interchangeably $G(\theta)=G(\sigma)=G(z)$. With this, we have
\begin{equation}
    (-\nabla_x^2 + m^2)G(\theta) = \delta^{(D)}_g(x,y)~.
\end{equation}
 Using the properties listed in Sec.\,\ref{sec:bitensors}, the Laplacian on $S^D$ now reduces to
\begin{equation}\label{eq:laplacian-scalar}
\begin{aligned}
    \nabla_x^2 G(\sigma) &= \frac{1}{\ell^2}(1-\sigma^2)G''(\sigma) -\frac{1}{\ell^2} D\, \sigma\, G'(\sigma)\\
    &=  \frac{1}{\ell^2}z(1-z) G''(z) + \frac{D}{2\ell^2}(1-2z)G'(z)~.
\end{aligned}
\end{equation}
Note that we are slightly abusing notation to keep the expressions succinct: in the first line of \eqref{eq:laplacian-scalar} the prime denotes derivative with respect to $\sigma$, while in the second line it denotes derivative with respect to $z$. Therefore, solving for the propagator reduces to solving  
\begin{equation}\label{eq:eom-scalar}
    z(1-z) G''(z) + \frac{D}{2}(1-2z)G'(z) -\ell^2 m^2 G(z) = -\ell^2 \delta^{(D)}_g(x,y)~.
\end{equation}
The solution is well known in terms of a hypergeometric function, and it reads 
\begin{equation}\label{eq:Green-scalar}
    G(z) = \ell^{2-D}\frac{\Gamma(\Delta)\Gamma(\bar\Delta)}{\Gamma(\frac{D}{2})(4\pi)^{\frac{D}{2}}}\,\hypgeo{\Delta}{\bar\Delta}{\frac{D}{2}}{z}~,
\end{equation}
where we have introduced $\Delta$ and $\bar\Delta$ 
\begin{equation}
  \Delta,\bar\Delta := \frac{1}{2}\left[ D-1 \pm \sqrt{(D-1)^2 -4m^2\ell^2} \right]~,
\end{equation}
which can be thought of as the analogue of conformal dimensions in AdS$_D$ adapted to $S^D$, since they satisfy
\begin{equation}\label{eq:mass-Delta}
       \ell^2m^2 =\Delta\bar\Delta~,\qquad D-1=\Delta+\bar\Delta~.
\end{equation}
A simple, but important, consistency check of \eqref{eq:Green-scalar} comes from verifying that it is the appropriate distribution that solves \eqref{eq:eom-scalar} in the coincident limit. Taking $x\to y$, or equivalently $z\to 1$ or $\theta \to 0$,  we find
\begin{equation}\label{eq:div-G-positiveD}
    G(\theta) \, \underset{\substack{x\to y \\ \theta\to 0}}{\longrightarrow} \,\frac{\Gamma\left( \frac{D}{2}-1 \right)}{4\pi^{\frac{D}{2}}}\frac{1}{\theta^{D-2}}~.
\end{equation}
This matches the expected flat space divergence, and the normalisation of $G(z)$ appropriately matches the delta function appearing in \eqref{eq:eom-scalar}.  

The propagator of a massive scalar field will be the building block of any other bosonic propagator one builds. For this reason, it will be useful to introduce the two-point function on the {\it unit} round sphere, ${\cal G}_m$, defined as
\begin{equation}\label{eq:unit-sphere-propagator}
    {\cal G}_m(z):=\frac{\Gamma(\Delta)\Gamma(\bar\Delta)}{\Gamma(\frac{D}{2})(4\pi)^{\frac{D}{2}}}\hypgeo{\Delta}{\bar\Delta}{\frac{D}{2}}{z}~.
\end{equation}
With this, we would rewrite \eqref{eq:Green-scalar} as $G(z) = \ell^{2-D} {\cal G}_m(z)$.

\subsection{Graviton}

This section complements the discussion in Sec.\,\ref{sec:graviton-propagator}. We had in \eqref{eq:graviton_full_propagator} an expression for the graviton propagator in the bitensor basis \eqref{eq:basis-sigma} written as
\begin{multline}\label{app:graviton_full_propagator}
    G^{\rho\sigma\lambda'\tau'}(x,y)  = g_0(z)\,\ell^4\sigma^{\rho(\lambda'}\sigma^{\tau')\sigma}+
    g_1(z)\,\ell^4\sigma^{(\rho}\sigma^{\sigma)(\lambda'} \sigma^{\tau')}+
    g_2(z)\,\ell^4\sigma^{\rho}\sigma^{\sigma}\sigma^{\lambda'}\sigma^{\tau'} + \\
    g_3(z)\,g^{\rho\sigma}g^{\lambda'\tau'} + 
    g_4(z)\,\ell^2\left[g^{\rho\sigma} \sigma^{\lambda'}\sigma^{\tau'} +
     \sigma^{\rho}\sigma^{\sigma} g^{\lambda'\tau'}\right]~,
\end{multline}
with $z$ a function of the geodesic distance on $S^D$ defined in \eqref{eq:geodesic-z}. Away from the coincident limit, the differential equation is 
\begin{equation}
     D_{\mu\nu\rho\sigma}G^{\rho\sigma\lambda'\tau'}(x,y) = 0~, 
\end{equation}
with $D_{\mu\nu\rho\sigma}$ in \eqref{eq:graviton operator}. This gives a system of six coupled ODEs with respect to $z$. Solving this system in the gauge \eqref{eq:super-gauge} leads to
{\allowdisplaybreaks
\begin{align} 
    g_0(z) =& \begin{aligned}[t]\label{eq:solution-g_i-0}
        \ell^{2-D}\Biggl[& \frac{(2-3D)\Gamma(D)}{2(D-1)(D-2)\Gamma\left(\frac{D}{2}\right)(4\pi)^{\frac{D}{2}}} + \frac{(D-3) D+4}{4 (D-2) (D-1)^3}{\cal G}_{\mathfrak{m}}''(z) \\
        &+\frac{D(1-2  z)}{2(D-2)(D-1)}{\cal G}_0'(z,D)-\frac{(D-3) D+4}{4 (D-2) (D-1)^3}{\cal G}_0''(z,D) \Biggr]~,
    \end{aligned} \\
    g_1(z) =& \begin{aligned}[t]
        \ell^{2-D}\Biggl[&\frac{(D-3) D+4}{4 (D-2) (D-1)^3}{\cal G}_{\mathfrak{m}}'''(z) - \frac{D}{D-2}{\cal G}_0'(z,D) \\
        &+\frac{D(1-2 z)}{2(D-2)(D-1)}{\cal G}_0''(z,D)-\frac{(D-3) D+4}{4 (D-2) (D-1)^3}{\cal G}_0'''(z,D)\Biggr]~,
    \end{aligned} \\
    g_2(z) =& \begin{aligned}[t]
        \ell^{2-D}\Biggl[&\frac{(D-3) D+4}{32 (D-2) (D-1)^3}{\cal G}_{\mathfrak{m}}''''(z) - \frac{(D+2)}{8(D-2)}{\cal G}_0''(z,D) \\
        &+\frac{D(1-2 z)}{16(D-2)(D-1)}{\cal G}_0'''(z,D)-\frac{(D-3) D+4}{32 (D-2) (D-1)^3}{\cal G}_0''''(z,D)\Biggr]~,
    \end{aligned} \\
    g_3(z) =& \begin{aligned}[t]
        \ell^{2-D}\Biggl[&\frac{(D (3 D-7)+6) \Gamma \left(D\right)}{2(D-2) (D-1)^3\Gamma\left( \frac{D}{2} \right)(4\pi)^{\frac{D}{2}}} + \frac{D}{(D-2)(D-1)}{\cal G}_{\mathfrak{m}}(z) \\
        &+\frac{D (D+1) (1-2z)}{4 (D-2) (D-1)^2}{\cal G}_{\mathfrak{m}}'(z)+\frac{(D-3) D+4 }{8 (D-2) (D-1)^3}{\cal G}_{\mathfrak{m}}''(z) \\
        &-\frac{D (1-2z)}{2 (D-2) (D-1)^2}{\cal G}_0'(z,D)-\frac{(D-3) D+4}{8 (D-2) (D-1)^3}{\cal G}_0''(z,D)\Biggr]~,
    \end{aligned} \\
    g_4(z) =& \begin{aligned}[t]\label{eq:solution-g_i-5}
        \ell^{2-D}\Biggl[& \frac{(D-3)}{4 (D-2) (D-1)^3}{\cal G}_{\mathfrak{m}}''(z)+\frac{((D-3) D+4) (1-2z)}{16 (D-2) (D-1)^3}{\cal G}_{\mathfrak{m}}'''(z) \\
        &+\frac{(D ((D-2) D-1)+6)}{8 (D-2) (D-1)^3}{\cal G}_0''(z,D)-\frac{((D-3) D+4) (1-2z)}{16 (D-2) (D-1)^3}{\cal G}_0'''(z,D)\Biggr]~,
    \end{aligned}
\end{align}}

\noindent where we have selected the solutions that only have a singularity when $x=y$.
The solution is written in terms of two special functions. The first one is ${\cal G}_{\mathfrak{m}}(z)$ as defined in \eqref{eq:Gm-H0}. The second is given by 
\begin{equation}
\begin{aligned}\label{eq:def-G0}
     {\cal G}_0(z) =& z\frac{\Gamma(D)}{\Gamma\left( \frac{D}{2}+1 \right)(4\pi)^{\frac{D}{2}}}\hypgeopq{3}{2}{1,1,D}{2,\frac{D}{2}+1}{z}~,
\end{aligned}
\end{equation}
Notice that ${\cal G}_0$ only enters through derivatives in \eqref{eq:solution-g_i-0}-\eqref{eq:solution-g_i-5}, and its first derivative reads
\begin{equation}\label{eq:G0prime_explicit}
    {\cal G}_0'(z,D) = \frac{\Gamma(D)}{\Gamma\left(\frac{D}{2}+1\right)(4\pi)^{\frac{D}{2}}}\hypgeo{1}{D}{\frac{D}{2}+1}{z}~.
\end{equation}
In this sense, the choice of gauge parameters in \eqref{eq:super-gauge} is simple: only ${}_2F_1$ hypergeometric functions and their derivatives enter in the components of the graviton propagator.  This expression can be simplified further. In particular, one can reduce the derivatives of these functions by using the ODEs that they satisfy,
\begin{equation}
\begin{aligned}\label{eq:diff-G0-Gm}
    z(1-z){\cal G}_0''(z,D) + \frac{D}{2}(1-2z) {\cal G}_0'(z,D) =& \frac{\Gamma(D)}{\Gamma\left( \frac{D}{2} \right)(4\pi)^{\frac{D}{2}}}~, \\
    z(1-z) {\cal G}_{\mathfrak{m}}''(z) +  \frac{D}{2}(1-2 z){\cal G}_{\mathfrak{m}}'(z) + \frac{2 (D-1)^2 D}{(D-3) D+4} {\cal G}_{\mathfrak{m}}(z) =& 0~.
\end{aligned}
\end{equation}
Finally, we note that ${\cal G}_{\mathfrak{m}}$ is the propagator of a massive scalar field with mass \eqref{eq:eff-mass-grav}; ${\cal G}_0$ is a massless scalar propagator up to the constant term due to ill-definedness on the round sphere. Recall that a massless scalar on $S^D$ has a zero mode corresponding to the constant solution; the constant term in the right-hand side of \eqref{eq:diff-G0-Gm} removes this contribution.

The normalisations entering \eqref{eq:solution-g_i-0}-\eqref{eq:solution-g_i-5} are determined by verifying that the corresponding distribution, Green's function, complies with \eqref{eq:graviton-green}. One simple way to do this is by matching the behaviour at $x\to y$ with the propagator in flat space. Another way is to actually define the appropriate distribution and verify that applying the differential operator gives the delta function on the right-hand side of \eqref{eq:graviton-green}. We will discuss this second route in App.\,\ref{app:distributions}.

\subsection{Proca fields}\label{app:proca_fields}

In Sec.\,\ref{sec:ghost-propagator} we presented the propagator for the ghost field, which shares some similarities with a Proca field. For completeness, we present here the propagator of the Proca field in our notation. The construction of this propagator on curved maximally symmetric spaces is well studied in the literature \cite{SchomblondSpindel:1976Vector,Bandaru:2024qvv,Allen:1985wd,GazeauTakook:1999MassiveVector,TsamisWoodard:2006Vector,Frob:2013qsa,Narain:2014Vector,BelokogneFolacciQueva:2016Vector}, and we particularly note \cite{Allen:1985wd} in which the two point function away from coincidence was first constructed, \cite{Frob:2013qsa} which discusses the importance of contact terms when constructing the covariant Feynman propagator from the time ordered two-point function, and \cite{Bandaru:2024qvv} which constructs the Euclidean Green's function with contact terms on $S^D$ in an explicitly symmetric manner.

The second-order differential operator for a Proca field of mass $m$ is given by
\begin{equation}\label{eq:Proca_op}
\begin{aligned}
    D_{\mu\nu} =& -g_{\mu\nu}\nabla^2 + \nabla_\mu\nabla_{\nu} + \left( m^2 + \frac{D-1}{\ell^2} \right)g_{\mu\nu} \\
    =& -g_{\mu\nu}\nabla^2 + \nabla_\nu\nabla_{\mu} + m^2\,g_{\mu\nu}~.
\end{aligned}
\end{equation}
We first note that unlike some of the other propagators in this paper, it will be important for us to distinguish between functions and distributions (see App.\,\ref{app:distributions} for our conventions). This is because the Proca propagator cannot be written as a regular distribution\footnote{Indeed this is already apparent in flat space where utilising the Fourier transform it can be deduced that the Proca propagator takes the form
\begin{equation}
    G^{\nu\rho}_y = \left[ \delta^{\nu\rho} - \frac{1}{m^2} \partial^\nu \partial^\rho \right]G_{y,m}~.
\end{equation}
The derivatives here should properly be treated as distributional derivatives which produce delta function terms when acting on $G_{y,m}$, the scalar propagator.}. The Green's function as a distribution obeys 
\begin{equation}\label{eq:Proca-greens}
    D_{\mu\nu}\, G^{\nu\rho'}_y = \Lambda_\mu^{\ \rho'}\delta_y^{(D)}~,
\end{equation}
where we note that we are now treating $y$ as a parameter of the distributions. We shall write the corresponding solution in terms of a regular part and a measure zero distribution at the coincident point as
\begin{equation}\label{eq:Proca-propagator}
    G^{\nu\rho'}_y = \iota G^{\nu\rho'}_{\text{reg.}}(x,y) + G^{\nu\rho'}_\text{con}~.
\end{equation}
The corresponding solution, respecting maximal symmetry and singularities only at $x=y$, reads
\begin{equation}\label{eq:Proca-terms}
\begin{aligned}
    G^{\nu\rho'}_{\text{reg.}}(x,y) =& \begin{aligned}[t]
    \frac{\ell^{2-D}}{m^2}\Biggl[& \left( \ell^2 M^2 \calG_{M}(z) -\frac{1}{2}(1-2z)\calG_{M}'(z) \right) \sigma^{\nu\rho'} \\ 
    +&\left( \frac{1}{2}(D-1)\calG_{M}'(z) -\frac{1}{4}(1-2z)\calG_{M}''(z) \right)\sigma^\nu\sigma^{\rho'}
    \Biggr]~, 
    \end{aligned}\\
    G^{\nu\rho'}_\text{con} =& \frac{\ell^2}{Dm^2}\sigma^{\nu\rho'}\delta^{(D)}_y
\end{aligned}
\end{equation}
where ${\cal G}_M(z)$ is the  scalar Green's function distribution on the unit round sphere, with
\begin{equation}\label{eq:GM-proca}
    {\cal G}_{M} = \frac{\Gamma(\Delta)\Gamma(\bar\Delta)}{\Gamma(\frac{D}{2})(4\pi)^{\frac{D}{2}}}\hypgeo{\Delta}{\bar\Delta}{\frac{D}{2}}{z}~.
\end{equation}
and the effective mass is 
\begin{equation}\label{eq:effective_mass}
    M^2= m^2 + \frac{D-2}{\ell^2}= \frac{\Delta\bar\Delta}{\ell^2}~.
\end{equation}
The necessity of considering the inclusion of measure zero contact terms is most clearly seen in the leading order divergence in the coincident limit. Unlike the scalar propagator which diverges as $\theta^{2-D}$, the Proca propagator has a term of order $\theta^{-D}$, which scales under $\theta\to\lambda \theta$ in the same way as the delta function.

That this is a solution to \eqref{eq:Proca-greens} as a distribution can be verified either by a comparison to the flat space result in the coincident limit, or by evaluation against a test function in the manner of Sec. \ref{sec:MS-derivation}.

It is also possible in this case to write the Proca propagator entirely in terms of the scalar propagator $G_y$ of mass $M$ as a distribution
\begin{equation}
    G_y^{\nu\rho'} = \frac{1}{m^2}\left[ \sigma \nabla^\nu \nabla^{\rho'} + \Delta \sigma^{\rho'}\nabla^{\nu} + \bar\Delta \sigma^{\nu}\nabla^{\rho'} + \Delta\bar\Delta \sigma^{\nu\rho'}\right]G_y
\end{equation}
where all derivatives are taken as distributional, and the second covariant derivative acting on the scalar propagator produces the contact term.

\section{\boldmath Distributions on \texorpdfstring{$S^D$}{spheres}}\label{app:distributions}

Despite the (perhaps misleading) name, neither delta functions nor Green's functions are actually functions on spacetime. Instead, they belong to a class of objects known as generalised functions, or distributions. In this section we will briefly review the formalism necessary to construct and manipulate these objects, as well as the abuses of notation common in physics and used throughout this paper.

\subsection{Scalar distributions in flat space}

To introduce distributions, we begin with the case of scalars on flat space. We start by defining a topological vector space\footnote{As the specific details are generally unnecessary for this paper, we will omit a rigorous description of the actual topologies imposed on these spaces. The interested reader can learn more in \cite{Hormander:2003Distributions}.}
$\mathscr{D}(\mathbb{R}^D)$ of `test functions'. In flat space it is common to choose the Schwartz space, $\mathcal{S}(\mathbb{R}^D)$,
\begin{equation}
    \mathscr{D}(\mathbb{R}^D) = \mathcal{S}(\mathbb{R}^D) = \left\{ f(x) \in C^\infty(\mathbb{R}^D) \,\Bigg\vert \sup_{x \in \mathbb{R}^D} |x^\mathbf{\alpha} \partial^{\mathbf{\beta}} f(x)| < \infty  \right\},
\end{equation}
for $\alpha,\beta$ multi-indices of size $D$. Intuitively, this may be thought of as the space of smooth functions which decay `suitably fast' at infinity.
The distributions on our manifold are then given by the continuous dual space\footnote{Again equipped with a suitable topology.} $\mathscr{D}'(\mathbb{R}^D)$ of continuous linear functionals on $\mathscr{D}(\mathbb{R}^D)$. We often call $\mathscr{D}'(\mathbb{R}^D)$ the space of tempered distributions. We will denote the pairing by 
\begin{equation}
    \langle \gendist, \phi \rangle~, \qquad\qquad \gendist \in \mathscr{D}'(\mathbb{R}^D)\,, \quad \phi \in \mathscr{D}(\mathbb{R}^D)~.
\end{equation}
A number of common algebraic tools extend directly to distributions through this pairing. For example, given a continuous linear operator $A:\mathscr{D}(\mathbb{R}^D) \to \mathscr{D}(\mathbb{R}^D)$ the adjoint operator $A^T:\mathscr{D}(\mathbb{R}^D) \to \mathscr{D}(\mathbb{R}^D)$, if it exists, is defined such that
\begin{equation}
    \int \dd^D x~ A \phi(x) \cdot \psi(x) = \int\dd^D x~ \phi(x) \cdot A^T \psi(x)~, \qquad \forall \phi, \psi \in \mathscr{D}(\mathbb{R}^D)~.
\end{equation}
The operator $A$ is then extended to distributions by 
\begin{equation}\label{eq:Rn-dist-adjoint}
    \langle A \gendist, \phi \rangle = \langle \gendist, A^T \phi \rangle~.
\end{equation}
In particular, we find that the derivative of a distribution is defined by 
\begin{equation}
    \langle \partial_\mu \gendist, \phi \rangle = \langle \gendist, -\partial_\mu\phi\rangle~,
\end{equation}
and that multiplication by smooth functions $f(x)$ with at most polynomial growth is given by
\begin{equation}
    \langle f \gendist, \phi \rangle = \langle \gendist, f\phi\rangle~.
\end{equation}
If we extend our Schwartz space to include complex-valued test functions, then we note that the Fourier transform $\mathcal{F}$ is a continuous, linear, bijective operator yielding the extension
\begin{equation}
    \langle \mathcal{F}\gendist, \phi \rangle = \langle \gendist, \mathcal{F}\phi \rangle~,
\end{equation}
with the usual rules about Fourier transforms such as derivatives and convolutions similarly following. Finally, we will sometimes wish to define a distribution which takes as a parameter another point $y \in \mathbb{R}^D$. When we want to emphasise this behaviour, we will sometimes explicitly include the parameter $y$ as a subscript:
\begin{equation}\label{eq:dist-y-param}
    \gendist_y \in \mathscr{D}'(\mathbb{R}^D)~.
\end{equation}
We now define two useful types of distributions for Green's function analysis.

\noindent \underline{Regular distributions:}
Any function $f(x)$ which is the product of a polynomial with elements of $L^p(\mathbb{R}^D)$, $p\geq 1$, can be used to form a tempered distribution $\iota f$, defined simply by integration against a test function as

\begin{equation}
    \langle \iota f, \phi \rangle = \int \dd^D x~ f(x) \phi(x)~.
\end{equation}
Distributions of this form are known as regular distributions.

\noindent \underline{The Delta distribution:}
We can define a distribution $\delta^{(D)}$ which simply evaluates test functions at $x=0$
\begin{equation}
    \langle \delta^{(D)}, \phi \rangle = \phi(0)~.
\end{equation}
It is common, especially in physics, to abuse notation and write this non-regular distribution as if it were a regular distribution derived from some function $\delta^{(D)}(x)$. This allows the object to be placed outside integrals and manipulated more easily, without continually integrating against test functions. We shall make use of this notation throughout the rest of the paper. A simple generalisation follows by translating the distribution to define $\delta^{(D)}_y$ obeying 
\begin{equation}
    \langle \delta^{(D)}_y, \phi\rangle = \phi(y)~.
\end{equation}
Again, we will commonly abuse notation and imagine that this follows as a regular distribution from the non-existent function $\delta^{(D)}(x,y) = \delta^{(D)}(x-y)$.

A further abuse of notation, which is commonly made to simplify notation, is to drop the map $\iota$ in defining regular distributions, identifying $\iota f$ and $f$ as equivalent. Care must be taken in doing this, as the space of regular distributions is not closed under differentiation, which can lead to confusion. Take, for example, the function 
\begin{equation}
    f(r) = \frac{\Gamma\left( \frac{D}{2}\right)}{2\pi^{\frac{D}{2}}}\frac{1}{2-D}\frac{1}{r^{D-2}}~, \qquad\qquad r>0, D>2
\end{equation}
in polar coordinates. On the one hand, when treated simply as a function, it is obvious that
\begin{equation}
    \nabla^2 f(r) = \begin{cases}
        0 & r > 0 \\
        \text{Undefined} & r=0
    \end{cases}~.
\end{equation}
On the other hand, the corresponding regular distribution obeys
\begin{equation}
    \nabla^2 \iota f = \delta^{(D)}~.
\end{equation}
We will be clear in the main text when the distinction between distributional and ordinary derivatives matters.

\subsection{Tensor-valued distributions on the sphere}

We can now consider the full technology needed for this paper. As the sphere is compact, we need not worry about fall-off conditions and can simply take the space of scalar test functions to be
\begin{equation}
    \mathscr{D}(S^D) \equiv C^\infty(S^D)~,
\end{equation}
with the corresponding distributions following from its continuous dual space $\mathscr{D}'(S^D)$.
To treat tensors, we follow \cite{BarGinouxPfaffle:2007WaveEquations} 
in constructing distributions on vector bundles.
Given a real vector bundle $E \to S^D$, we will choose our test functions to be 
\begin{equation}
    \mathscr{D}(S^D, E^*) = \Gamma(S^D, E^*)\,,
\end{equation}
the space of smooth sections over the dual bundle. This defines naturally the space of distributions over $E$ as the space of continuous linear maps $\mathscr{D}(S^D,E^*) \to \mathbb{R}$ which we denote
\begin{equation}
    \mathscr{D}'(S^D, E)~.
\end{equation}
We note that given a real vector space $V$ we can define $V$-valued distributions as continuous linear maps $\mathscr{D}(S^D,E^*) \to V$ whose space we denote
\begin{equation}
    \mathscr{D}'(S^D,E,V)~.
\end{equation}
In particular, it will be useful for us to consider the case of tensor-valued fields which live in the vector bundle $E = T^n S^D$. We shall denote the elements of these spaces by $\phi_{\mu_1 \ldots \mu_n} \in \mathscr{D}(S^D,(T^*)^n S^D)$ and $\gendist^{\mu_1 \ldots \mu_n} \in \mathscr{D}'(S^D,T^n S^D)$ to ensure that the abstract index contraction 
\begin{equation}
    \langle \gendist^{\mu_1 \ldots \mu_n}, \phi_{\mu_1 \ldots \mu_n} \rangle
\end{equation}
is manifestly scalar. As an example, the graviton propagator is a distribution parametrised by a point $y\in S^D$:
\begin{equation}\label{eq:graviton-prop-space}
    G_{y}^{\rho\sigma\lambda'\tau'} \in \mathscr{D}'(S^D, T^2S^D, T_{y}^2 S^D)~.
\end{equation}

Much of the flat space technology carries over directly. Addition, multiplication by a smooth function and extension of linear operators obey the same rules as in flat space. In particular given a linear operator $A: \mathscr{D}(S^D, E^*) \to \mathscr{D}(S^D, F^*)$ we define the adjoint $A^T: \mathscr{D}(S^D, F) \to \mathscr{D}(S^D, E)$ by the property that
\begin{equation}\label{eq:SD-adjoint-def}
    \int_x A \phi (\psi) = \int_x \phi (A^T \psi)~, \qquad \forall ~\phi \in \mathscr{D}(S^D, E^*)\,,\quad \psi \in \mathscr{D}(S^D, F)~.
\end{equation}
This then extends $A$ to distributions in the same way as \eqref{eq:Rn-dist-adjoint}.

Additionally, while in flat space it was simple to treat partial differentiation as a map between scalar functions (i.e. component-wise), on the sphere it will be necessary to work covariantly. The covariant derivative $\nabla_\mu$ defines a map $\nabla: \mathscr{D}(S^D,(T^*)^n S^D) \to \mathscr{D}(S^D,(T^*)^{n+1} S^D)$ and thus by the adjoint a natural map on distributions $\nabla: \mathscr{D}'(S^D,T^{n} S^D) \to \mathscr{D}'(S^D,T^{n+1} S^D)$ as
\begin{equation}
    \langle \nabla^\nu \gendist^{\mu_1 \ldots \mu_n}, \phi_{\nu \mu_1 \ldots \mu_n} \rangle = - \langle \gendist^{\mu_1 \ldots \mu_n}, \nabla^\nu \phi_{\nu \mu_1 \ldots \mu_n} \rangle~.
\end{equation}

\noindent \underline{Regular distributions:}
Given any $f_{\mu_1 \ldots \mu_n} \in \mathscr{D}(S^D,(T^*)^n S^D)$ we can define a regular distribution on the sphere $(\iota f)^{\nu_1  \ldots \nu_n} \in \mathscr{D}'(S^D,T^n S^D)$ via
\begin{equation}\label{eq:reg-dist-def}
    \langle (\iota f)^{\nu_1  \ldots \nu_n} , \phi_{\nu_1 \ldots \nu_n} \rangle = \int_x g^{\nu_1 \mu_1} \ldots g^{\nu_n \mu_n} f_{\mu_1 \ldots \mu_n} \phi_{\nu_1 \ldots \nu_n}~, \qquad \forall \phi_{\nu_1 \ldots \nu_n} \in \mathscr{D}(S^D,(T^*)^n S^D)~.
\end{equation}
Notice that under our conventions the information about the metric and volume form is held by the distribution and not by the test function. Throughout the main text we shall again usually drop the distinction between $f$ and $\iota f$, except where explicit care is needed.

\noindent \underline{The delta distribution:}
Again we define the scalar delta distribution $\delta^{(D)}_y \in \mathscr{D}'(S^D)$ such that
\begin{equation}
    \langle\delta^{(D)}_y, \phi \rangle = \phi(y)~,
\end{equation}
implying that if the delta distribution were regular, we might write a corresponding `delta function' as
\begin{equation}
    \delta_g^{(D)}(x,y)\,,
\end{equation}
with the property that
\begin{equation}
    \int_x \delta^{(D)}_g(x,y) \phi(x) = \phi(y)~.
\end{equation}
On the sphere where covariant derivatives at $x$ and $y$ must be carefully distinguished we define $\nabla_{\mu'}\delta^{(D)}_y$ to behave naturally as
\begin{equation}\label{eq:d_y-delta}
    \langle \nabla_{\mu'}\delta^{(D)}_y, \phi \rangle =  \nabla_{\mu'}\langle\delta^{(D)}_y, \phi \rangle = \nabla_{\mu'}\phi(y) = \langle -\Lambda^{\mu}_{\ \mu'}\nabla_\mu \delta^{(D)}_y, \phi \rangle~.
\end{equation}
Tensor-valued delta functions follow in much the same way, extracting a component at $y$ through a distribution
\begin{equation}
    (\delta_y^{(D)})_{\nu_1' \ldots \nu_n'}^{\mu_1 \ldots \mu_n} \in \mathscr{D}'(S^D, T^n S^D, (T^*)^n_y S^D) \text{ defined as } \langle (\delta_y^{(D)})_{\nu_1' \ldots \nu_n'}^{\mu_1 \ldots \mu_n}, \phi_{\mu_1 \ldots \mu_n} \rangle = \phi_{\nu_1' \ldots \nu_n'}(y)~.
\end{equation}
In fact, we can somewhat simplify this notation by noting that the definition of multiplication by a smooth function extends naturally to multiplication by a smooth section of a tensor bundle.
Since $\Lambda_\mu^{\ \nu'}$ reduces to the identity at $x=y$, we can write
\begin{equation}
    (\delta_y^{(D)})_{\nu_1' \ldots \nu_n'}^{\mu_1 \ldots \mu_n} = \Lambda^{\mu_1}_{\ \ \nu_1'} \ldots \Lambda^{\mu_n}_{\ \ \nu_n'}\delta_y^{(D)}~.
\end{equation}
In the case of symmetric spin-2 fields, we therefore have that the appropriate delta function is (again with a slight abuse of notation) written as
\begin{equation}
    \Lambda_{\mu}^{\ (\rho'}\Lambda_{\nu}^{\ \sigma')}\delta_g^{(D)}(x,y)~.
\end{equation}

\subsection{Symmetry of Green's functions}\label{app:distribution_symmetry}

It will also be helpful at various points in our analysis to use the fact that `delta functions' and `Green's functions' are swap-symmetric under $x \leftrightarrow y$. While this notion makes sense for a genuine function of two variables $f(x,y)$, it is somewhat more complicated to demonstrate this for the well-defined object $\delta^{(D)}_y$, a distribution with just one parameter. Let's begin by examining scalar distributions - we might informally capture swap symmetry by saying that for all `suitable functions' $\phi$ of two variables
\begin{equation}
    \int_{x,y} \delta^{(D)}(x,y) \phi(x,y) = \int_{x,y} \delta^{(D)}(x,y) \phi(y,x)~.
\end{equation}
Indeed we can reformulate our delta function precisely as a swap-symmetric distribution on the product space $S^D \times S^D$. To do this we note that a distribution $\gendist_y$ depending smoothly on a parameter $y \in S^D$ induces a map $ \tilde \gendist: \mathscr{D}(S^D) \to \mathscr{D}(S^D)$ by
\begin{equation}\label{eq:dist-to-function-def}
    \tilde \gendist f(y) = \gendist_y(f)~, \qquad\qquad \forall ~f \in \mathscr{D}(S^D)\, ,\quad y \in S^D~.
\end{equation}
Secondly we observe that since $\mathscr{D}(S^D) \xhookrightarrow{\iota} \mathscr{D}'(S^D)$ we have a natural symmetric bilinear form defined as
\begin{equation}
    \langle f, g \rangle_\iota = \langle \iota f, g \rangle = \langle \iota g, f \rangle = \int_x f(x) g(x)~, \qquad \forall~ f,g \in \mathscr{D}(S^D)~,
\end{equation}
which is nothing more than the usual function inner product. The Schwartz kernel theorem then guarantees that the natural map on products $\hat \gendist: f \otimes g \to \langle \tilde \gendist f, g \rangle_\iota$ extends to a unique distribution $\hat \gendist \in \mathscr{D}'(S^D \times S^D)$. As we might hope, in the case where $\gendist_y = \iota K(x,y)$ is a regular distribution coming from some kernel we obtain
\begin{equation}
    \langle \hat \gendist, \phi \rangle = \int_{x,y} K(x,y) \phi(x,y) \qquad \forall \phi \in \mathscr{D}(S^D \times S^D) ~.
\end{equation}
Note that this construction is also consistent with \eqref{eq:d_y-delta} as the lift of $\nabla_{\mu'}\delta^{(D)}_y$ to a distribution on $S^D \times S^D$ is indeed $\nabla_{\mu'}\hat\delta^{(D)}$.

We can now construct a natural condition for a distribution created in this way to be swap symmetric. Defining the swap operator $S: S^D \times S^D \to S^D \times S^D$ which simply exchanges factors, we can 
pull this back to act on both test functions $\mathscr{D}(S^D \times S^D)$ and distributions $\mathscr{D}'(S^D \times S^D)$. Given that $\mathscr{D}(S^D) \otimes \mathscr{D}(S^D)$ is dense in $\mathscr{D}(S^D \times S^D)$ it then suffices to check that
\begin{equation}
    \langle \tilde\gendist f, g \rangle_\iota = \langle  f, \tilde\gendist g \rangle_\iota~,\qquad\qquad \forall f,g \in \mathscr{D}(S^D)~.
\end{equation}
We can check that these properties hold very trivially in our cases of interest. Firstly, $\tilde \delta^{(D)} = \text{id}$, and so swap symmetry follows immediately for the delta function. 

Finally, let us see that Green's functions are swap symmetric. Consider an elliptic, self-adjoint differential operator $\mathcal{D}: \mathscr{D}(S^D) \to \mathscr{D}(S^D)$ with $\ker(\mathcal{D})=0$. The inverse is given by the Green's operator $\tilde{G}$ obeying $\mathcal{D} \tilde{G} = \tilde{G} \mathcal{D} = \text{id}$. It immediately follows that the Green's distribution $G_y$ defined by $\langle G_y, f \rangle = \tilde{G}f(y)$ obeys 
\begin{equation}
    \mathcal{D} G_y = \delta^{(D)}_y~.
\end{equation}
Swap symmetry also follows on the extension of the Green's function $\hat G \in \mathscr{D}'(S^D \times S^D)$ since
\begin{equation}
    \langle \tilde G f, g \rangle_\iota = \langle \tilde G f, \mathcal{D} \tilde{G} g \rangle_\iota = \langle \mathcal{D} \tilde G f,  \tilde{G} g \rangle_\iota = \langle  f, \tilde G g \rangle_\iota~.
\end{equation}
For tensor-valued distributions such as the graviton propagator, similar reasoning applies. We simply note here that the appropriate space for the distribution $\hat{G}^{\rho\sigma\lambda'\tau'}$ is $\mathscr{D}'(S^D \times S^D, T^2S^D \boxtimes T^2S^D)$, where $\boxtimes$ represents the external tensor product of vector bundles defined as follows: Let $X$,$Y$ be manifolds with $E\to X$, $F \to Y$ vector bundles. Given the natural projections $\pi_X: X\times Y \to X$ and $\pi_Y: X\times Y \to Y$ we define
\begin{equation}
    E \boxtimes F = (\pi_X^* E) \otimes (\pi_Y^* F)
\end{equation}
as a vector bundle over $X \times Y$. Intuitively, this is the vector bundle with fibre $E_x \otimes F_y$ at the point $(x,y) \in X \times Y$.

\section{\boldmath Propagators on \texorpdfstring{$\mathbb{R}^D$}{RD}}\label{app:flat}

In this appendix, we report on the graviton and ghost propagators in Euclidean flat space ($\mathbb{R}^D$). These expressions are useful to verify that the propagators constructed on the sphere comply with the appropriate UV divergence as points coincide.

In analogy with the notation in Sec.\,\ref{sec:bitensors}, in flat space we consider two points $x,y \in \mathbb{R}^D$, with associated tangent spaces $T_x \mathbb{R}^D, T_y\mathbb{R}^D$;  unprimed indices are associated to $x$, whereas primed indices are associated to $y$. $\Lambda^{\mu\nu'}$ is the metric between $T_x\mathbb{R}^D$ and $T_y\mathbb{R}^D$, and due to the simplicity of flat space, this is effectively $\delta^{\mu\nu'}$. We denote the geodesic distance between the two points as $r=|x-y|$; $\hat r^\mu \equiv \partial^\mu r$ and $\hat r^{\mu'}\equiv \partial^{\mu'}r$ are the unit outward pointing vectors.

The Green's function problem for the graviton in this case is 
\begin{equation}\label{eq:appFlatGEQ}    D_{\mu\nu\rho\sigma}G^{\rho\sigma\lambda'\tau'}(x,y) = \Lambda_{\mu}^{\ (\lambda'}\Lambda_{\nu}^{\ \tau')}\delta^D(x-y)~,
\end{equation}
where all differential operators are implicitly acting on the $x$ coordinate. The propagator that solves this differential equation is
\begin{multline}\label{eq:flat space graviton}
    G^{\rho\sigma\lambda'\tau'}(x,y) = G_0(r)\Lambda^{\rho(\lambda'}\Lambda^{\tau')\sigma}+ G_1(r)\hat{r}^{(\rho} \Lambda^{\sigma)(\lambda'} \hat{r}^{\tau')} \\+ G_2(r)\hat{r}^{\rho}\hat{r}^{\sigma}\hat{r}^{\lambda'}\hat{r}^{\tau'} + G_3(r)\delta^{\rho\sigma}\delta^{\lambda'\tau'}+ G_4(r)\left[\delta^{\rho\sigma} \hat{r}^{\lambda'}\hat{r}^{\tau'} + \hat{r}^{\rho}\hat{r}^{\sigma} \delta^{\lambda'\tau'} \right]~,
\end{multline}
where
\begin{equation}\label{eq:flat space coefficients}
\begin{aligned}
    G_0(r) =& \frac{1}{r^{D-2}} \frac{\Gamma \left(\frac{D}{2}-1\right)}{64\pi ^{\frac{D}{2}} (\varepsilon -1)^2}\frac{2 ((D-2) \xi  (\varepsilon  (5 \varepsilon -8)+4)+2 (\varepsilon -2) ((D-3) \varepsilon +2))}{D-2}~, \\
    G_1(r) =& \frac{1}{r^{D-2}} \frac{\Gamma \left(\frac{D}{2}-1\right)}{64\pi ^{\frac{D}{2}} (\varepsilon -1)^2} 4 \left(D (\varepsilon  ((\xi -2) \varepsilon +4)-4)-2 (\xi -1) \varepsilon ^2\right) ~,\\
    G_2(r) =& \frac{1}{r^{D-2}} \frac{\Gamma \left(\frac{D}{2}-1\right)}{64\pi ^{\frac{D}{2}} (\varepsilon -1)^2} (-D) (\varepsilon -2) ((D-2) \xi  (3 \varepsilon -2)-2 (D-3) \varepsilon -4)~, \\
    {G_3(r) =}&{\frac{1}{r^{D-2}} \frac{\Gamma \left(\frac{D}{2}-1\right)}{64\pi ^{\frac{D}{2}} (\varepsilon -1)^2} \frac{-(D-2) \xi  (\varepsilon -2) (3 \varepsilon -2)+2 D (\varepsilon -2) \varepsilon -6 \varepsilon ^2+8}{D-2}\;,} \\
    G_4(r) =& \frac{1}{r^{D-2}} \frac{\Gamma \left(\frac{D}{2}-1\right)}{64\pi ^{\frac{D}{2}} (\varepsilon -1)^2} (\varepsilon -2) ((D-2) \xi  (3 \varepsilon -2)-2 (D+1) \varepsilon +4)~.
\end{aligned}
\end{equation}

The ghost propagator on $\mathbb{R}^D$ satisfies the differential equation
\begin{equation}\label{eq:appFlatGhEQ}
    \left[ -\delta_{\mu\nu} \nabla^2 - \left(1-\frac{2}{\varepsilon}\right) \partial_\mu\partial_\nu \right]G^{\nu\rho'}(x,y) = \Lambda_\mu^{\ \rho'}\delta^D(x-y)~.
\end{equation}
Notice that in contrast to the sphere, here we do not have to subtract the contribution from zero modes since the space is non-compact. The solution to \eqref{eq:appFlatGhEQ} reads 
\begin{align}\label{eq:appflat_ghost}
G^{\nu\rho'}(r) &= \frac{\Gamma\left(\frac{D}{2}-1\right)}{16\pi^{\frac{D}{2}}}\left[ \frac{3\varepsilon-2}{\varepsilon-1}\Lambda^{\nu\rho'} - (D-2)\frac{\varepsilon-2}{\varepsilon-1}\hat r^\nu\hat r^{\rho'} \right]\frac{1}{r^{D-2}} \;.
\end{align}

\bibliographystyle{ytphys}
\bibliography{references}

\end{document}